\documentclass[sts]{imsart}

\RequirePackage{amsthm,amsmath,amsfonts,amssymb}
\RequirePackage[authoryear]{natbib}
\RequirePackage[colorlinks,citecolor=blue,urlcolor=blue]{hyperref}
\RequirePackage{graphicx}
\RequirePackage{booktabs}
\RequirePackage{array}
\RequirePackage{subcaption}

\startlocaldefs

\endlocaldefs

\begin{document}

\begin{frontmatter}
\title{Integrating transmission modelling principles into model-based geostatistics for the analysis of helminth infection data}
\runtitle{Integrating transmission modelling principles into geostatistics}

\begin{aug}
\author[A]{\fnms{Emanuele}~\snm{Giorgi}\ead[label=e1]{e.giorgi@bham.ac.uk}}
\author[A]{\fnms{Claudio}~\snm{Fronterre}\ead[label=e2]{c.fronterre@bham.ac.uk}}
\author[B]{\fnms{Peter J.}~\snm{Diggle}\ead[label=e3]{p.diggle@lancaster.ac.uk}}

\address[A]{Emanuele Giorgi is Professor of Statistical Science and Claudio Fronterre is Senior Research Fellow, BESTEAM, Department of Applied Health Sciences, University of Birmingham, Birmingham, UK\printead[presep={\ }]{e1,e2}.}
\address[B]{Peter J. Diggle is Distinguished University Professor Emeritus, CHICAS, Lancaster Medical School, Lancaster University, Lancaster, UK\printead[presep={\ }]{e3}.}
\end{aug}

\begin{abstract}
Helminthiases are parasitic infections caused by multicellular worms and remain among the most prevalent neglected tropical diseases. A large body of research on mathematical modelling has produced conceptual frameworks that explain how these parasites are acquired, distributed among hosts and detected. Model-based geostatistics has been increasingly used to map helminth infections, but has not always drawn on these insights. We bridge this gap by proposing a model-based geostatistical framework that applies to the many helminths that are acquired from the environment and whose adult worms do not multiply within the host. We show how this framework addresses common statistical challenges in the analysis of helminth infection data, such as the joint modelling of multiple diagnostics and the impact of mass drug administration, while providing a wider range of predictive targets than standard geostatistical models. We illustrate this through applications to hookworm in Kenya and lymphatic filariasis in West Africa. We also show that the proposed framework is closely related to the N-mixture models used to estimate animal abundance, and use this link to draw insights into issues of identifiability and the design of surveys assessing the burden of helminth infections.
\end{abstract}

\begin{keyword}
\kwd{geostatistics}
\kwd{helminthiasis}
\kwd{infection intensity}
\kwd{mass drug administration}
\kwd{multiple diagnostics}
\kwd{neglected tropical diseases}
\kwd{worm burden}
\end{keyword}

\end{frontmatter}

\section{Introduction}
\label{sec:intro}

Helminthiases are parasitic infections caused by multicellular worms, or helminths, 
and constitute some of the most prevalent neglected tropical diseases (NTDs) globally. 
The diseases that are the primary focus of this paper collectively affect over one billion people, with the greatest burden concentrated in low- and middle-income countries across sub-Saharan Africa, Southeast Asia, and Latin America \citep{pullan2014, who2021}. Despite their 
biological and clinical diversity, these infections share a number of epidemiological characteristics that have important implications for surveillance and control. All are transmitted through the environment, either directly or through insect vectors, rather than by person-to-person contact. This leads to strong spatial clustering of infection,  reflecting local variation in transmission intensity. Parasite populations are highly aggregated among hosts, so that a small proportion of individuals harbour the majority of the worm burden while most carry few or no worms
\citep{anderson1992}. Morbidity is predominantly a consequence of heavy worm burden 
rather than infection per se, so that the intensity of infection (i.e. the number of worms harboured by an individual, usually measured indirectly through egg or microfilarial counts) is a more direct indicator of disease burden than prevalence alone. At the same time, these diseases differ in their biology and the way in which intensity 
is measured. For soil-transmitted helminths (STH) and schistosomiasis, intensity is usually quantified through egg counts in stool or urine, which capture the output of egg-producing female worms. For lymphatic filariasis (LF), intensity is measured through microfilarial counts in blood or, more commonly in modern surveillance, through rapid antigen tests that detect circulating filarial antigen from adult worms but do not quantify burden.

These diagnostic differences have direct consequences for monitoring and evaluation. Control
of these infections relies on mass drug administration (MDA), in which anthelmintic drugs are
given at regular intervals to entire at-risk populations without prior diagnosis. For STH and
schistosomiasis, MDA is usually targeted at school-age children and aims to control morbidity,
whereas for LF it is delivered community-wide in order to interrupt transmission. The World
Health Organization (WHO) has established infection intensity thresholds as the primary basis
for programmatic decision-making in helminthiasis control. For STH, elimination as a public
health problem is defined as a prevalence of moderate-to-heavy intensity infections below 2\%,
while for schistosomiasis it is defined as a prevalence of heavy-intensity infections below
1\%, with intensity classes in both cases defined by egg count thresholds \citep{who2021}. For
LF, the decision to stop MDA and move to post-MDA surveillance is based on the prevalence of
antigenaemia or microfilaraemia measured through epidemiological monitoring surveys and
transmission assessment surveys \citep{who2025lf}. Although antigen-based tests are
increasingly favoured for their higher sensitivity and operational simplicity, particularly in
low-endemicity settings approaching elimination, they measure a different biological signal
from microfilarial counts. Microfilarial tests detect larvae whose density is suppressed
rapidly by treatment, whereas antigen tests detect circulating products of adult worms, which
survive treatment for longer than larvae. As a result, their relationship shifts after
treatment rounds in ways that complicate the interpretation of surveillance data
\citep{irvine2016, stolk2022}. Understanding the relationship between different diagnostic
measures of the same underlying infection is therefore of direct programmatic importance, both
for interpreting surveillance data and for calibrating the stopping rules that govern MDA
programmes \citep{amoah2020}.

The mechanistic modelling of helminth infections is a long established research area, whose origins go back to the work of \citet{kostitzin1934}, and which has since grown into a substantial body of models for the soil-transmitted helminths, schistosomiasis and the filarial infections \citep{andersonmay1985, truscott2016, coffeng2015}. These models derive the distribution of infection in a host population from explicit assumptions about how worms are acquired, develop within the host and are lost, so that their parameters have a direct biological meaning. This comes at the cost of generality, since each model is built around the biology of a single parasite. Statistical regression models follow the opposite approach. They are designed to be widely applicable and are usually agnostic to the disease under study. Generally, it is the judicious choice of covariates that enables regression models to be tailored to a specific disease context.

Model-based geostatistics (MBG) extends regression models to account for residual spatial variation, and has become the established approach for mapping disease risk, particularly in low- and middle-income countries, where data often come from spatially sparse surveys \citep{diggle2016}. This includes helminth infections, for which geostatistical models of prevalence are now well established \citep{pullan2011, magalhaes2011}, and to a lesser extent of intensity \citep{clements2006, vounatsou2009, giorgi2017}. These models retain the disease agnostic nature of regression, which is generally regarded as one of their strengths. In this paper we argue that grounding geostatistical models more closely in the biology of the disease brings important advantages that have not yet been fully explored. These include a biologically motivated basis for combining data from multiple diagnostics, greater interpretability of the model parameters and a wider set of predictive targets than would otherwise be available.

Our aim in this paper is to bring mechanistic modelling and MBG together, while remaining firmly grounded in the statistical tradition. Where needed, we favour pragmatic choices, making simplifying assumptions about the biology of infection that help the identifiability of the model, which mathematical modellers may be more hesitant to make. After introducing the two motivating applications in Section~\ref{sec:mot_examples}, we review transmission modelling and MBG applied to helminth infections in Section~\ref{sec:lit_review}, and make the case for a stronger integration of the principles of transmission modelling into MBG. In Section~\ref{sec:model} we propose a doubly stochastic geostatistical model (DSGM) that embeds the hierarchical representation of worm burden and egg output used in transmission models \citep{truscott2019} within MBG, together with its extensions to multiple diagnostics and MDA and the predictive targets it supports. Section~\ref{sec:inference} describes parameter estimation and the assessment of calibration, and Section~\ref{sec:applications} presents the applications to hookworm in Kenya and LF in West Africa. In Section~\ref{sec:nmixture} we show that the DSGM is closely related to the N-mixture models used in ecology to estimate animal abundance \citep{royle2004}, and use this correspondence to explain issues about the identifiability of some of the model parameters. In Section~\ref{sec:frontend} we contrast our proposal with the alternative of using geostatistical predictions as inputs to transmission models \citep{retkute2021, touloupou2022}. Section~\ref{sec:discussion} concludes with a discussion of the wider applicability of the framework and directions for future research.

R code for all the analyses, run on simulated data with the same structure as the original
data, is available at \url{https://giorgistat.github.io/dsgm}.

\section{Motivating examples}
\label{sec:mot_examples}

We focus on two motivating examples that highlight distinct statistical challenges in the analysis of infection intensity data. The first concerns hookworm infection, where the aim is to draw predictive inference on both the prevalence and intensity of infection from egg count data that exhibit severe overdispersion. The second concerns lymphatic filariasis, where the objective is to jointly model two diagnostics that capture correlated but biologically distinct signals of the same underlying infection.
 
\begin{figure*}[t]
  \centering
  \includegraphics[width=\textwidth]{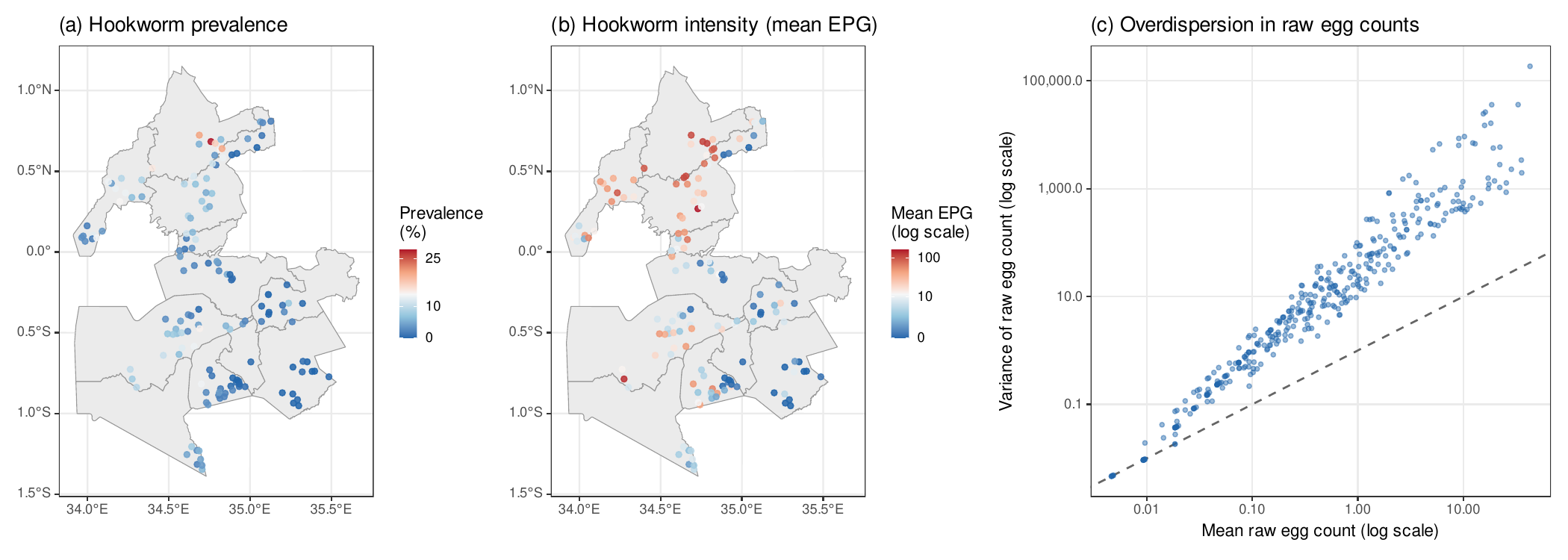}
  \caption{Hookworm infections in Western Kenya.
    (a)~Observed prevalence and (b)~mean EPG per school location.
    (c)~Empirical variance against mean of raw egg counts, aggregated by
    school-year on a log--log scale; the dashed line marks Poisson equality.}
  \label{fig:sth}
\end{figure*}

Hookworm infection, caused by \textit{Necator americanus} and \textit{Ancylostoma duodenale}, is transmitted through contact with faecally contaminated soil and is endemic across sub-Saharan Africa, South and Southeast Asia, and Latin America. It is a leading cause of iron-deficiency anaemia, particularly among school-aged children and women of reproductive age \citep{pullan2014}. Control relies on periodic MDA of anthelmintic drugs, with WHO treatment guidelines and elimination targets expressed in terms of both prevalence and intensity, the latter quantified as eggs per gram of faeces (EPG) using the Kato-Katz technique. We use data from school-based hookworm surveys conducted between 2012 and 2018 across the western and Rift Valley counties of Bungoma, Busia, Vihiga, Kakamega, Kisumu, Kericho, Bomet, Kisii, Nyamira, Homa Bay, and Migori, as part of the monitoring and evaluation of the Kenyan national school-based deworming programme \citep[2012--2017,][]{mwandawiro2019} and its ten-year impact assessment \citep{okoyo2023}. Figure~\ref{fig:sth}(a--b) shows the spatial distribution of survey schools coloured by observed prevalence and mean EPG respectively, revealing strong spatial heterogeneity in both outcomes. Figure~\ref{fig:sth}(c) plots the empirical variance against the mean of
the raw egg counts, summed across the two Kato-Katz smears, aggregated by school-year on a log--log scale. Except at the lowest means, the points lie well above the line of Poisson equality, reflecting the well-documented aggregation of worm burdens among hosts.

\begin{figure*}[t]
  \centering
  \includegraphics[width=\textwidth]{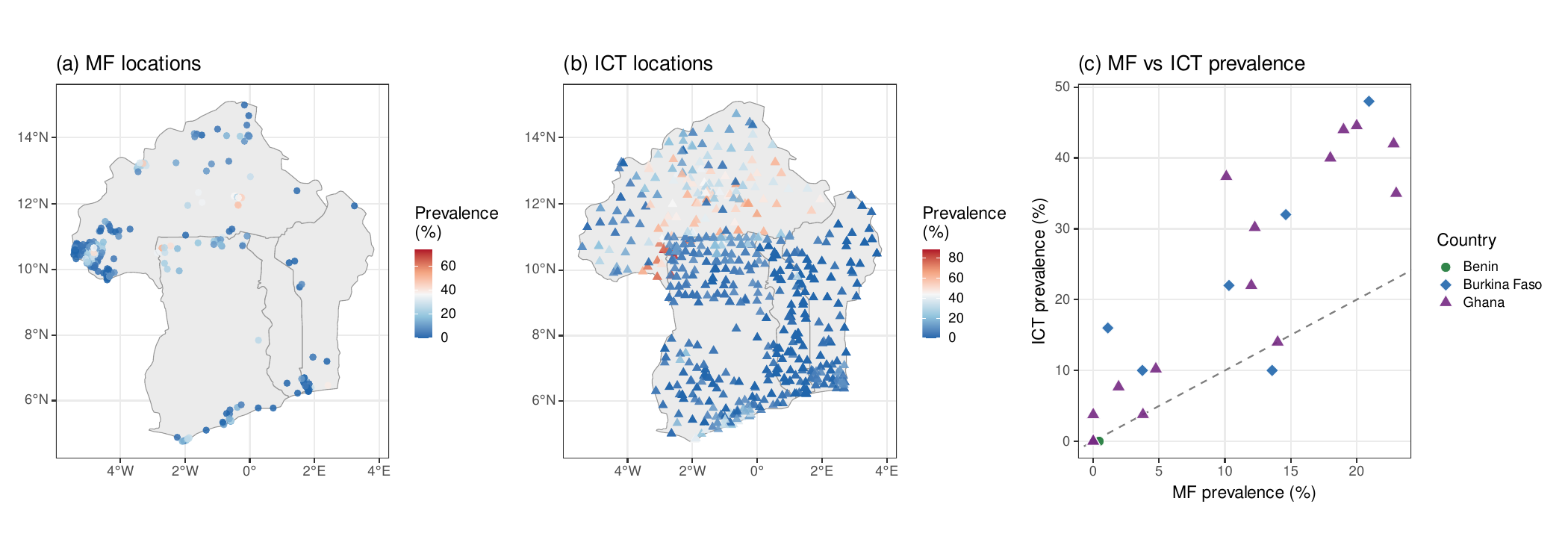}
  \caption{Lymphatic filariasis in West Africa.
    Survey locations for (a)~MF blood smear and (b)~ICT diagnostic tests,
    coloured by observed prevalence.
    (c)~ICT against MF prevalence at co-sampled locations by country; the dashed
    line is the line of equality between diagnostics.}
  \label{fig:lf}
\end{figure*}

LF is a mosquito-borne parasitic infection caused by \textit{Wuchereria bancrofti}, leading to lymphoedema and hydrocele in chronic cases. National programmes, following WHO guidelines, deliver MDA with ivermectin and albendazole, and assess programme milestones through prevalence surveys using one of two diagnostic tools. The microfilaraemia  blood smear detects circulating microfilariae (MF), reflecting the current larval output of adult worms. The immunochromatographic test (ICT) detects circulating filarial antigen shed by adult worms. It is more sensitive than the MF smear, particularly at low endemicity, but measures a different biological signal that responds more slowly to treatment. We use pre-MDA survey data from Benin, Burkina Faso, Ghana and Togo, extracted from the Expanded Special Project for Elimination of Neglected Tropical Diseases (ESPEN, \url{https://espen.afro.who.int/}), an electronic platform disseminating subnational NTD programme data in support of elimination goals. Figures~\ref{fig:lf}(a--b) show the spatial distribution of MF and ICT survey locations respectively, both coloured by observed prevalence. The two diagnostic types cover largely complementary geographic areas, so that analysing them in isolation would discard substantial spatial information. Figure~\ref{fig:lf}(c) plots ICT against MF prevalence at co-sampled locations: points lie systematically above the identity line, consistent with the higher sensitivity of antigen detection. Reconciling the two diagnostics requires a joint model with a shared underlying infection process.

\section{Two modelling traditions}
\label{sec:lit_review}

In this section we review the two approaches that are the focus of this paper, transmission modelling and model-based geostatistics, both of which have been used to analyse data on the intensity of helminth infections. The two have largely served different research questions and have developed in parallel, with limited cross-fertilisation of ideas. We argue that a closer connection between these two traditions can lead to more insightful models, and we make the case for a geostatistical framework that draws on the strengths of both.

\subsection{Transmission modelling}
\label{sec:lit_tm}

By a \textit{transmission model} we mean a model in which the distribution of infection in a host population is derived from explicit mathematical assumptions about how parasites are acquired, develop within the host and are lost, so that its parameters have a direct biological interpretation. Such models may be deterministic, typically systems of differential equations for the mean worm burden, or stochastic, including individual-based models that simulate the burden of each host \citep{andersonmay1985, truscott2016}. Here we focus on approaches that have embedded such biologically derived assumptions within a statistical framework, so that all or some of the parameters can be estimated through a likelihood function. These approaches offer the most natural point of connection with model-based geostatistics.

Transmission models for helminths have been developed primarily to answer questions about the dynamics of infection and its control. These include understanding what sustains infection at its endemic equilibrium \citep{andersonmay1985}, predicting the impact of MDA under different levels of coverage \citep{anderson2014}, identifying the conditions under which transmission can be interrupted \citep{truscott2016}, and estimating quantities that cannot be observed directly, such as worm life span and drug efficacy \citep{basanez2012, irvine2016}. The emphasis is generally on mechanism and on projection over time, rather than on describing how infection varies across space, although some studies have stressed the importance of spatial heterogeneity \citep[e.g.][]{hollingsworth2015, truscott2019}.

For helminths, the central state variable is the \textit{worm burden}, that is, the number of adult worms of a given species living in an individual host at a given time. In most species adult worms do not multiply within the host, so the burden of an individual increases only through the acquisition of new infective stages, either from the environment or through an insect vector. In the simplest formulation, which relates the force of infection to the mean burden, worms are acquired at rate $\lambda$ and survive for a mean time $\tau$. The mean burden $\mu(t)$ satisfies
\begin{equation}
\label{eq:foi}
\frac{\mathrm{d}\mu(t)}{\mathrm{d}t} = \lambda - \frac{\mu(t)}{\tau},
\end{equation}
and reaches the equilibrium $\mu^* = \lambda\tau$, so that, given the worm life span, the force of infection can be inferred from the mean burden. In Section~\ref{sec:model} we shall argue that the force of infection depends on environmental conditions, sanitation and patterns of exposure, and is therefore naturally suited to geostatistical modelling.

Beyond the force of infection, the transmission modelling literature has identified several mechanisms that should be considered in the analysis of data on the intensity of infection. We group them into three layers within a hierarchical structure, each defined conditionally on the one before.
\begin{enumerate}
    \item[(i)] Given the mean worm burden in the population, how many worms each host harbours and how these are divided between males and females.
    \item[(ii)] Given the number of male and female worms in a host, how many eggs or microfilariae that host produces.
    \item[(iii)] Given this output, how many eggs or microfilariae are detected in the diagnostic sample.
\end{enumerate}

The first layer is characterised by the strong aggregation of worms among hosts, with most hosts harbouring few or no worms and a minority harbouring many. This has led to the negative binomial distribution becoming the standard model for the number of worms per host \citep[e.g.][]{anderson1992, shaw1995}, motivated by the fact that its interpretation arises as a Poisson distribution whose mean varies among hosts according to a Gamma distribution, reflecting heterogeneity in exposure or susceptibility \citep{truscott2016}. Aggregation may also vary with the level of infection, increasing as the mean burden and prevalence fall \citep[e.g.][]{kura2022} and has accordingly been modelled as function of prevalence \citep{truscott2019} or of the mean egg count \citep{kazienga2023}, although this does not hold for every parasite \citep{pion2006}. The worms in each host are, in turn, allocated to either sex independently, with a probability of being female that is close to one half for soil transmitted helminths but lower for schistosomes, whose sex ratio is male biased \citep{maywoolhouse1993, beltran2010}. Since the sex of each worm is assigned independently of the number of worms in the host, hosts with many females also tend to harbour many males \citep{may1977, maywoolhouse1993}, so that aggregation concentrates both sexes in the same hosts and increases the chance that a female finds a mate. Whether a female is then mated depends on the mating system, which is polygamous for most nematodes, so that a single male can fertilise all females in a host, and monogamous for schistosomes, in which case worms form pairs.

The second layer describes how the output of eggs or microfilariae depends on the number of worms in a host. At low burdens, output per worm may be reduced because females are less likely to share the host with a male, and only mated females are fertile \citep{may1977, maywoolhouse1993}. This makes transmission inefficient at low levels of infection and gives rise to a transmission breakpoint, that is, a mean burden below which too few fertile eggs are produced for the parasite population to persist \citep{macdonald1965, basanez2012}. At high burdens, output may instead be reduced by crowding, with egg production per female declining as the number of worms in the host increases \citep{andersonschad1985, medleyanderson1985}. This is usually modelled as an exponential or power function of the number of females \citep{truscott2016}, or as a saturating function of female worm load \citep{malizia2022}. Under these functional forms the reduction in output due to crowding is small when burdens are low, so that proportionality to the number of mated females is a reasonable approximation in settings where most hosts harbour few worms. Without direct worm counts, the effect of crowding is moreover difficult to separate from other sources of variation in egg counts \citep{andersonschad1985, neves2021}.

The third layer accounts for the fact that the recorded count is a noisy measurement of the host's egg output. Egg excretion fluctuates from day to day, with a variance that rises steeply with the mean \citep{andersonschad1985}, and diagnostic procedures such as the Kato-Katz technique examine only a small sample of stool. Conditionally on the number of worms, and hence on the expected output of the host, counts are therefore commonly modelled as negative binomial \citep{devlas1992, truscott2019}, so that this overdispersion adds to that arising from the aggregation of worms among hosts. The sensitivity of the diagnostic also decreases at low intensity \citep{barenbold2017, grolimund2022}. Unlike the first two layers, this variation depends on the diagnostic protocol rather than on the biology of the parasite.

\subsection{Model-based geostatistics}
\label{sec:lit_geo}

Model-based geostatistics (MBG) has become the established approach for mapping spatial variation in prevalence of helminth infections \citep[e.g.][]{magalhaes2011, diggle2016}. In its standard form, a stationary Gaussian process is placed on the linear predictor of a binomial model for prevalence, so that spatial correlation is used to borrow strength between nearby surveys and to predict, with a coherent measure of uncertainty, at locations where no data have been collected. These properties are particularly valuable for the spatially sparse survey designs typical of NTD control programmes. However, the Gaussian process used to capture the combined effect of unmeasured environmental and social factors does not carry any biological interpretation.

Geostatistical models for the intensity of infection are less common. \citet{alexander2000} introduced a spatial model for individual counts of \textit{Wuchereria bancrofti} microfilariae based on the negative binomial distribution, with a log-linear mean that includes a spatially correlated random effect. \citet{clements2006} extended this approach to map \textit{Schistosoma mansoni} egg counts across East Africa. \citet{vounatsou2009} argued that the negative binomial can give misleading inference when many zero counts arise from unexposed individuals, and proposed a zero inflated negative binomial model in which non-stationarity is introduced through a weighted combination of independent stationary processes defined on ecological sub-regions, each with its own variance and scale. \citet{giorgi2017} instead modelled the prevalence and intensity of \textit{Loa loa} microfilaraemia jointly, linking the two outcomes through a latent bivariate Gaussian process. In all of these models the Gaussian process acts directly on the mean of the observed outcome. The distribution of the counts is chosen mainly on grounds of goodness of fit, and any biological interpretation is given afterwards rather than built into the structure of the model.

Similar limitations arise in the two further problems addressed in this paper, namely the joint analysis of data from multiple diagnostics and the estimation of the impact of MDA. For multiple diagnostics, \citet{amoah2020} proposed a geostatistical framework for combining prevalence data from different tests and applied it to \textit{Loa loa} mapping. However, as in the examples given above, the relationship between diagnostics is estimated purely from the data, and no biological reasoning is built into the model formulation. For the impact of MDA, statistical approaches have mostly focused on individual responses to treatment in follow-up studies, without accounting for space. \citet{walker2016} used mixed effects models to estimate the reduction in schistosome egg counts in children after treatment with praziquantel. \citet{wang2017} proposed zero inflated Bayesian hierarchical models for the same purpose in livestock. \citet{clark2022cid} used hidden Markov models, combining Kato-Katz and antigen test results, to estimate the probabilities of clearance and reinfection over six months after treatment. None of these approaches is designed to analyse data from the repeated cross-sectional surveys of control programmes, in which different locations are surveyed at different times and with different treatment histories. \citet{giorgi2026dast} address this issue within a geostatistical framework, but model prevalence rather than the egg counts themselves. This prevents the effect of MDA from being represented through its action on the worm burden, so that the relative impact of a treatment round cannot depend on the level of endemicity.

\subsection{The case for a biologically motivated geostatistical framework}
\label{sec:lit_case}

The review above shows that the two traditions have complementary strengths. Transmission models encode a well established account of how worms are distributed among hosts and how they give rise to diagnostic outcomes, but have made limited use of spatial statistical methods. Geostatistical models address this gap directly by allowing prediction at unsampled locations, but current approaches lack a more explicit biological formulation, which limits interpretability. 

In this paper, we propose a unified geostatistical framework for helminth infections in humans whose adult worms do not multiply within the host, which incorporates the key concepts of transmission modelling into its structure. We then show that this offers the following advantages over existing geostatistical approaches.
\begin{itemize}
    \item Its parameters have a direct biological interpretation.
    \item A single model delivers a richer set of predictive targets, which can be tailored to the public health question of interest.
    \item The relationship between multiple diagnostics is derived from the biology of infection, according to what each diagnostic measures.
    \item The impact of MDA can be modelled through its effect on the worm burden or on the output of eggs or microfilariae.
\end{itemize}

\section{A doubly stochastic geostatistical modelling framework}
\label{sec:model}

Let us assume we have collected data on individuals $j= 1, \ldots, n_i$ at locations $x_i$ and times $t_i$, $i = 1, \ldots, n$;
the same location may be surveyed at more than one time but assume different individuals are sampled at each time point $t_i$. Each diagnostic outcome $Y_{ij}$ is a raw count of transmission stages released by the parasites, such as eggs or MF, detected in a biological sample from individual $j$ at location $x_i$ and time $t_i$.
The amount of material examined can differ between surveys, for example through the
number of Kato-Katz smears read or the volume of blood examined. Raw counts are
therefore routinely converted to a standard unit, such as eggs per gram of faeces (EPG),
by multiplying them by a known standardisation factor, which we denote by $v_i > 0$ and
allow to vary across surveys. Table~\ref{tab:ntds} lists the main helminthiases relevant to MDA programmes, either as
targets of MDA or, in the case of \textit{L.~loa}, because of its implications for the
safety of MDA. For each infection, the table reports the mating rule, the transmission stage
counted, the material examined, examples of alternative diagnostics and the model component
on which MDA acts.
We make the simplifying assumption that temporal variation in
infection over the study period is attributable to MDA. This rests on two premises.
First, the helminth infections considered here are chronic conditions that do not
exhibit marked seasonality. Second, we assume that secular trends over the study
period, for example from changes in water, sanitation and hygiene, are negligible
compared with the effect of treatment, so that, in the absence of treatment, the
spatial distribution of infection can be regarded as stable over the time span of the data.

\begin{table*}[t]
\centering
\small
\caption{Examples of helminthiases to which the proposed modelling framework applies, with
the features relevant to their modelling: mating rule, transmission stage counted (with the
material examined, which determines $v_i$), examples of alternative diagnostics, and the
model component on which MDA acts. The abbreviations stand for KK, Kato-Katz; MF,
microfilariae; CFA, circulating filarial antigen; ICT, immunochromatographic test; FTS,
filariasis test strip; CCA/CAA, circulating cathodic/anodic antigen.}
\label{tab:ntds}
\begin{tabular}{>{\raggedright\arraybackslash}p{3.2cm}>{\raggedright\arraybackslash}p{2.1cm}>{\raggedright\arraybackslash}p{3.5cm}>{\raggedright\arraybackslash}p{3.2cm}>{\raggedright\arraybackslash}p{1.5cm}}
\hline
Infection & Mating & Count $Y_{ij}$ ($v_i$) & Alternative diagnostic & MDA acts on \\
\hline
Hookworm, \textit{T.~trichiura} & Polygamous & Eggs, KK (smears read) & -- & $\mu_{ij}$ \\
\textit{A.~lumbricoides} & None$^\dagger$ & Eggs, KK (smears read) & -- & $\mu_{ij}$ \\
Schistosomiasis & Monogamous & Eggs, KK or urine filtration (smears, urine volume) & CCA/CAA & $\mu_{ij}$ \\
\textit{O.~viverrini}, \textit{C.~sinensis} & None$^\ddagger$ & Eggs, KK (smears read) & PCR (species confirmation) & $\mu_{ij}$ \\
Lymphatic filariasis & Polygamous & MF in blood (blood volume) & CFA (ICT, FTS) & $\mu_{ij}$, $\alpha_i$ \\
Onchocerciasis & Polygamous & MF in skin snips (snip weight) & Nodules & $\alpha_i$ \\
\textit{Loa loa} & Unknown & MF in day blood (blood volume) & RAPLOA$^\S$ & $\alpha_i$$^\P$ \\
\hline
\end{tabular}

\smallskip
{\footnotesize $^\dagger$Unmated females shed detectable unfertilised eggs.
$^\ddagger$Hermaphroditic, so that $p_f = 1$; eggs are morphologically similar to those of
minute intestinal flukes, so that KK specificity may be imperfect where these co-occur.
$^\S$Reported history of eye worm; partly reflects past burden.
$^\P$Where exposed to ivermectin through onchocerciasis or lymphatic filariasis
programmes.}

\end{table*}

\begin{figure*}[t]
  \centering
  \includegraphics[width=0.8\linewidth]{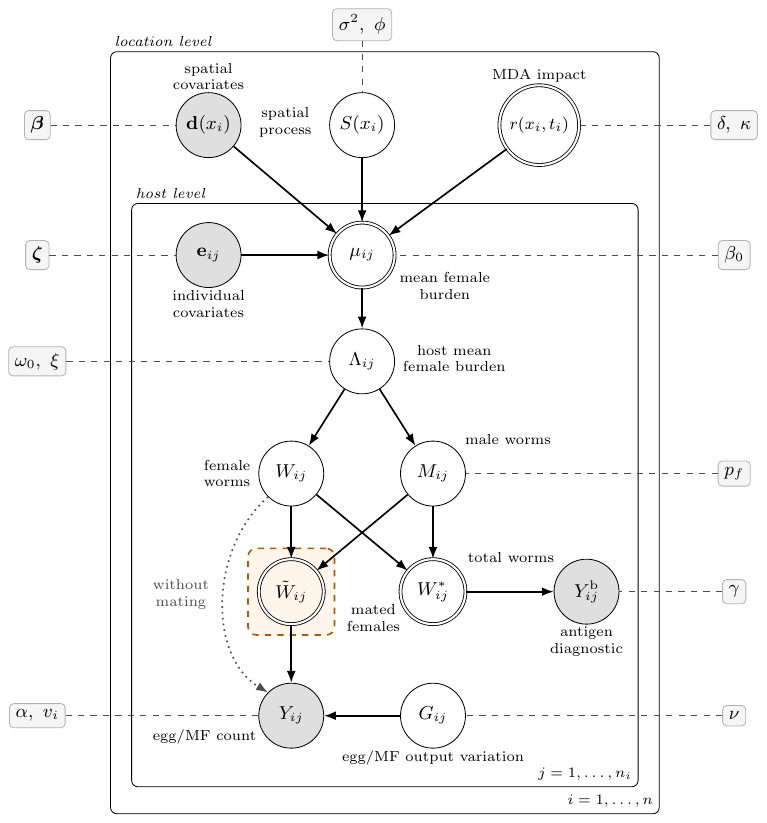}
  \caption{Directed acyclic graph of the doubly stochastic geostatistical model. Open circles are latent variables, shaded
    circles observed data, and double borders deterministic functions or random variables that are fully determined when conditioned on their parents;
    grey circles are parameters and known constants. The orange box marks the mating step, whose rule depends on the parasite (Table~\ref{tab:ntds}).
    Without mating, the count depends directly on the females $W_{ij}$ (dotted arrow). The
    alternative diagnostic $Y^{\text{b}}_{ij}$ appears only in the joint model of
    Section~\ref{sec:joint_diag}.}
  \label{fig:dag}
\end{figure*}

Figure~\ref{fig:dag} summarises the model, which has two stochastic layers (hence ``doubly stochastic geostatistical model'', or DSGM): an external, location-level layer, governed by $\mathbf{d}(x_i)$ and a stationary isotropic Gaussian process $S(x)$, and a within-host layer, which determines the parasite burden and its detection. The spatial process $S(x)$,
$x \in \mathcal{A} \subset \mathbb{R}^2$, has mean zero and covariance function
$\text{Cov}(S(x), S(x')) = \sigma^2 \rho(\|x - x'\|; \phi)$, where $\sigma^2 > 0$ is the
marginal variance, $\phi > 0$ is a scale parameter and $\rho(\cdot\,; \phi)$ is a valid
correlation function. This process captures spatial variation in parasite burden that is
not explained by covariates. Conditionally on $S(x_i)$, the mean number of female
parasites harboured by individual $j$ at location $x_i$ is
\begin{equation}
\label{eq:log-wb}
    \log \mu_{ij} = \beta_0 + \mathbf{d}(x_i)^\top \boldsymbol{\beta} + \mathbf{e}_{ij}^\top \boldsymbol{\zeta} + S(x_i),
\end{equation}
where $\mathbf{d}(x_i)$ is a vector of location-level covariates (such as environmental
variables) with coefficients $\boldsymbol{\beta}$, and $\mathbf{e}_{ij}$ is a vector of
individual-level covariates (such as age and sex) with coefficients $\boldsymbol{\zeta}$. This regression can be interpreted in terms of the force of infection $\lambda$ defined in \eqref{eq:foi}, which we now denote as $\lambda_{ij}$. At equilibrium, the mean worm burden is $\lambda_{ij}\tau$, and since each worm is female with probability $p_f$,
\[
\log \mu_{ij} = \log \lambda_{ij} + \log \tau + \log p_f.
\]
If worm lifespan and sex ratio are constant across the study region, the last two terms are absorbed into $\beta_0$, and \eqref{eq:log-wb} becomes a regression model for the log force of infection. The exponentiated coefficients are then multiplicative effects on the rate of worm acquisition, and $S(x)$ describes residual spatial variation in transmission. For two individuals $j$ and $k$ from surveys $i$ and $l$, with the same characteristics $\mathbf{e}_{ij} = \mathbf{e}_{lk}$, the relative force of infection is
\[
\frac{\lambda_{ij}}{\lambda_{lk}} = \exp\left\{\left[\mathbf{d}(x_i)-\mathbf{d}(x_l)\right]^\top \boldsymbol{\beta} + S(x_i) - S(x_l)\right\},
\]
which does not depend on $\tau$ and $p_f$. This interpretation, however, requires equilibrium between acquisition and loss of worms, which holds only in the absence of recent treatment, an assumption which we revisit in Section~\ref{sec:mda_impact}.

The within-host layer starts from the parasite burden. To represent the aggregation of parasites among
hosts, we introduce a host-specific mean female burden $\Lambda_{ij}$ which, conditionally
on $S(x_i)$, follows a Gamma distribution with mean $\mu_{ij}$ and shape $\omega > 0$.
Conditionally on $\Lambda_{ij}$, the numbers of female and male parasites, $W_{ij}$ and
$M_{ij}$, are independent Poisson variables with means $\Lambda_{ij}$ and
$\Lambda_{ij}(1 - p_f)/p_f$, where $p_f$ is the probability that a parasite is female. It
follows that $W_{ij}$ is negative binomial with mean $\mu_{ij}$ and variance
\begin{equation}
    \text{Var}\left\{W_{ij} \mid S(x_i) \right\} = \mu_{ij} + \frac{\mu_{ij}^2}{\omega},
\end{equation}
so that smaller values of $\omega$ correspond to greater aggregation. The total burden
$W^*_{ij} = W_{ij} + M_{ij}$ is also negative binomial, with mean $\mu_{ij}/p_f$ and the
same $\omega$, and $W_{ij} \mid W^*_{ij} \sim \text{Binomial}(W^*_{ij}, p_f)$. Because
$p_f$ is not identifiable from the data considered here, it must be fixed from external
information. Adult sex ratios are rarely measured directly in human helminth infections,
and an even ratio, $p_f = 0.5$, is the conventional assumption in transmission models of
soil-transmitted helminths \citep[p.~148]{truscott2016}. Departures from an even ratio
have been reported for schistosomes, whose adult sex ratio is male-biased
\citep{maywoolhouse1993}. For the other infections considered here, evidence on the adult
sex distribution is weaker, and assuming an even ratio is a pragmatic choice. We
therefore set $p_f = 0.5$ in both applications.

The aggregation of helminths among hosts often varies with the level of infection.
Aggregation increases as prevalence falls for hookworm and schistosomes
\citep{truscott2019, kura2022}, and the aggregation of egg counts declines with
increasing mean intensity for all three soil-transmitted helminths \citep{kazienga2023},
whereas that of \textit{Loa loa} microfilariae appears independent of intensity
\citep{pion2006}. Where aggregation varies with the level of infection, we therefore
propose the power-law specification
\begin{equation}
\label{eq:omega-dd}
    \omega_{ij} = \omega_0\,\mu_{ij}^{\xi},
\end{equation}
where $\omega_0 > 0$ is a baseline aggregation level and $\xi \geq 0$ governs the
strength of the density dependence. For ease of notation, we write $\omega$ for $\omega_{ij}$ in the rest of
the paper unless stated otherwise.

Only mated females produce eggs or MF, and how mating is represented depends on
the parasite (Table~\ref{tab:ntds}). For hookworm and \textit{T.~trichiura}, one
could assume polygamous mating, as is standard for soil-transmitted helminths
\citep[p.~148]{truscott2016}, in which a single male is sufficient to mate all
females in a host; this within-host structure has been used for hookworm
Kato-Katz counts by \citet{truscott2019} and \citet{grolimund2022}. The same
assumption is natural for the filarial worms, being used in transmission models
of lymphatic filariasis \citep{stolk2006, irvine2015} and consistent with
\textit{Onchocerca volvulus} males being mobile and able to mate with females in
several nodules \citep{plaisier1990}. For \textit{Loa loa}, whose mating system
is unknown (Table~\ref{tab:ntds}), polygamy could be assumed by analogy with the
other filariae. Under polygamy, the number of mated females is
$\tilde W_{ij} = W_{ij}\, I(M_{ij} \geq 1)$. Assuming, as in \citet{maywoolhouse1993}, that male and female worms are distributed together, each worm being female with probability $p_f$, it follows from their eq.~(4) that
\begin{equation}
\label{eq:mated}
\begin{split}
P(\tilde W_{ij} = a) ={}& \mathrm{NB}(a;\, \mu_{ij}, \omega)\\
&- \mathrm{NB}(a;\, \mu_{ij}/p_f, \omega)\, p_f^{\,a},
\end{split}
\end{equation}
for $a = 1, 2, \ldots$,
where $\mathrm{NB}(\cdot\,; \mu, \omega)$ denotes the negative binomial probability mass
function with mean $\mu$ and aggregation parameter $\omega$, and the second term is the
probability that a host harbours $a$ females and no males. The expectation and variance of the number of mated female worms are
\begin{align}
\label{eq:mated_mean}
\tilde\mu_{ij} = \mathrm{E}(\tilde W_{ij}) &= \mu_{ij}\left\{1 - \eta_{ij}^{-(\omega+1)}\right\}, \\
\label{eq:mated_var}
\mathrm{Var}(\tilde W_{ij}) &= \tilde\mu_{ij} - \tilde\mu_{ij}^2 \nonumber\\
  &\quad + \mu_{ij}^2\left(1 + \frac{1}{\omega}\right)\left\{1 - \eta_{ij}^{-(\omega+2)}\right\},
\end{align}
where $\eta_{ij} = 1 + (1 - p_f)\mu_{ij}/(p_f\,\omega)$, so that $\eta_{ij}^{-\omega}$ is the probability that a host harbours no males. Equation~\eqref{eq:mated_mean} is the mean number of mated females given by \citet[eqs.~(19) and (33)]{maywoolhouse1993}, which generalises \citet[eq.~(C.4)]{may1977} to a biased sex ratio, and equation~\eqref{eq:mated_var} follows by direct calculation. Hence, $1 - \eta_{ij}^{-(\omega+1)} = \tilde\mu_{ij}/\mu_{ij}$ is the proportion of females that are mated, which tends to one at high burden. For constant $\omega$ and small $\mu_{ij}$, a first-order expansion of $\eta_{ij}^{-(\omega+1)}$ around $\eta_{ij} = 1$ shows that this proportion is approximately $(1 + 1/\omega)(1 - p_f)\mu_{ij}/p_f$, so that the mean number of mated females declines with the square of $\mu_{ij}$. However, stronger aggregation (smaller $\omega$) raises the proportion mated at any given burden, since males and females then tend to occur in the same hosts. With density-dependent aggregation \eqref{eq:omega-dd}, the behaviour at low burden depends on $\xi$. For $\xi < 1$ the proportion of mated females falls towards zero as $\mu_{ij} \to 0$, approximately as $\mu_{ij}^{1-\xi}$, so that $\tilde\mu_{ij}$ declines as $\mu_{ij}^{2-\xi}$. For $\xi > 1$, infected hosts carry many worms and nearly all females are mated. In summary, the mating step introduces no additional parameters but, because the probability that a female is mated increases with the burden, it induces a form of density dependence whose strength at low transmission is governed jointly by $\omega_0$ and $\xi$.

Mating is not required in all infections. For \textit{A.~lumbricoides}, unmated females shed unfertilised eggs that are detected by microscopy. For the liver flukes \textit{O.~viverrini} and \textit{C.~sinensis}, which are hermaphrodites, every adult worm produces eggs (formally $p_f = 1$). In these cases one sets $\tilde W_{ij} = W_{ij}$ (dotted arrow in Figure~\ref{fig:dag}), so that $\tilde\mu_{ij} = \mu_{ij}$. For schistosomes, which pair monogamously, $\tilde W_{ij} = \min(W_{ij}, M_{ij})$, and the corresponding expressions are given in Appendix~\ref{app:mono}. Unless stated otherwise, the expressions that follow refer to polygamous mating.

Conditionally on $\tilde W_{ij}$, the count varies because the output of eggs, larvae or MF
changes over time and they are unevenly distributed within the sample
\citep{andersonschad1985, devlas1992}. We represent this through a multiplier $G_{ij}$ on output, following a Gamma
distribution with mean one and shape $\nu > 0$, which captures day-to-day
variation in egg or MF output, assuming that a single sample (one stool or one
blood draw) is taken per individual, and model
\begin{equation}
\label{eq:pois_offset}
    Y_{ij} \mid \tilde W_{ij}, G_{ij} \sim \text{Poisson}\left(\alpha_i \, \tilde W_{ij}\, G_{ij}\right),
    \qquad \alpha_i = \alpha / v_i,
\end{equation}
where the Poisson layer accounts for the uneven distribution of eggs or MF
within the material examined. Marginally over $G_{ij}$, $Y_{ij} \mid \tilde W_{ij}$ is negative binomial with mean
$\alpha_i \tilde W_{ij}$ and aggregation parameter $\nu$. Reading more
material from the same sample changes only $\alpha_i$, through $v_i$, and leaves
$\nu$ unchanged. With $s_i$ independent samples per individual, for example
stools collected on different days, each sample receives its own multiplier, so
that the total count given $\tilde W_{ij}$ is
$\mathrm{NB}(s_i \alpha_i \tilde W_{ij}, s_i \nu)$; \citet{grolimund2022}
similarly separate day-to-day variation from variation between smears of the
same stool. \citet{truscott2019} also use a negative binomial for egg counts given the
mated females, additionally allowing egg output per worm to decline with burden and fixing the egg count aggregation parameter at 0.8 for hookworm. Here, $\alpha > 0$ is the mean count per unit of
standardised material (for example, EPG) produced by a single mated female, combining
fecundity, survival of the transmission stages in the sample and the sensitivity of the
diagnostic procedure, and $\alpha_i$ is the corresponding expected raw count in survey $i$,
so that $v_i Y_{ij}$ has conditional mean $\alpha \tilde W_{ij}$ whatever protocol is
used. We place the offset on the rate of detection rather than on $\mu_{ij}$, since the
number of parasites harboured by a host does not depend on how much material is examined,
and an offset on $\mu_{ij}$ would, under \eqref{eq:omega-dd}, make aggregation depend on
the protocol.

Conditionally on $S(x_i)$, the mean and variance of $Y_{ij}$ are
\begin{align}
    \mathrm{E}\left\{Y_{ij} \mid S(x_i)\right\} &= \alpha_i\, \tilde\mu_{ij}, \\
    \mathrm{Var}\left\{Y_{ij} \mid S(x_i)\right\} &= \alpha_i\, \tilde\mu_{ij}
      + \alpha_i^2\left(1 + \frac{1}{\nu}\right)\mathrm{Var}(\tilde W_{ij}) \nonumber\\
      &\quad + \frac{\alpha_i^2}{\nu}\,\tilde\mu_{ij}^2,
\end{align}
with $\tilde\mu_{ij}$ and $\mathrm{Var}(\tilde W_{ij})$ given by \eqref{eq:mated_mean} and
\eqref{eq:mated_var}. Hence $Y_{ij}$ is overdispersed relative to a Poisson distribution even conditionally on $S(x_i)$. This overdispersion has three sources, namely the discreteness of the burden, since each mated female adds $\alpha_i$ to the expected count, the aggregation of parasites among hosts, governed by $\omega$, and the variability of output, governed by $\nu$. Marginally, $S(x)$ adds a further source by making mean burdens vary between locations.

With a single sample per individual, $\alpha$ and $\nu$ are identified only through the parametric form of the model, from the proportion of zero counts and the shape of the distribution of small positive counts. They trade off against each other and against the aggregation parameters. How well they are identified depends on the number of individuals and the spread of intensities in the data. Without mating, the mean count would depend on $\alpha$ and $\beta_0$ only through $\alpha e^{\beta_0}$, so that a higher output per worm could not be distinguished from a higher burden. Mating breaks this symmetry, because the proportion of mated females depends on the burden itself, but only where this proportion varies across locations, which requires some locations with low burden, and either constant $\omega$ or $\xi < 1$. Where the data are weakly informative, as for small data sets or low intensities, identifiability can be aided by penalising $\alpha$ and $\nu$ towards values reported in the parasitological literature or, in a Bayesian setting, through informative priors. 

Since $P(Y_{ij} = 0 \mid \tilde W_{ij}) = (1 + \alpha_i \tilde W_{ij}/\nu)^{-\nu}$, the
probability of a positive count is
\begin{equation}
\label{eq:prob_gr_zero}
\begin{split}
    P(Y_{ij} > 0 \mid S(x_i)) &= \pi(\mu_{ij};\, \omega, \alpha_i, \nu)\\
    &= \sum_{w=1}^{\infty} P(\tilde W_{ij} = w)\\
    &\qquad \times \left\{1 - (1 + \alpha_i w/\nu)^{-\nu}\right\},
\end{split}
\end{equation}
which has no closed form for finite $\nu$ and is evaluated as described in
Section~\ref{sec:inference}. As $\nu \to \infty$, applying the probability generating
function of the negative binomial, $\mathrm{E}(s^{W}) = [\omega/\{\omega + \mu(1 - s)\}]^\omega$
for mean $\mu$, to both terms of \eqref{eq:mated} at $s = e^{-\alpha_i}$ gives
\begin{equation}
\label{eq:prob_gr_zero_pois}
\begin{split}
    \pi(\mu_{ij};\, \omega, \alpha_i, \infty) ={}& 1 - \eta_{ij}^{-\omega}
    - \left[\frac{\omega}{\omega + \mu_{ij}(1 - e^{-\alpha_i})}\right]^\omega\\
    &+ \left[\frac{\omega}{\omega + \mu_{ij}(1/p_f - e^{-\alpha_i})}\right]^\omega,
\end{split}
\end{equation}
whose three terms correspond, respectively, to hosts without males, hosts whose
females yield no eggs or MF in the sample irrespective of mating, and hosts in which both events
occur. Examining more material, which corresponds to a smaller $v_i$, lowers
$P(Y_{ij} = 0 \mid \tilde W_{ij})$ for any burden, so diagnostic prevalence increases with
the amount of material examined, most markedly where burdens are low and a single mated
female is most likely to go undetected.

Throughout the paper, the term \textit{prevalence} refers to diagnostic prevalence, that is,
the probability of a positive result on a given diagnostic test under a given protocol, such
as \eqref{eq:prob_gr_zero} for a count, rather than to the true prevalence of infection,
$P(W^*_{ij} \geq 1)$, which is not directly observable.

\subsection{Joint modelling of multiple diagnostics}
\label{sec:joint_diag}

We now consider settings where two diagnostics are available, possibly at different
locations, namely a count $Y_{ij}$, as described in the previous sections, and a binary
outcome $Y^{\text{b}}_{ij}$ indicating the presence of adult parasites. The alternative
diagnostics in Table~\ref{tab:ntds}, which are examples rather than an exhaustive list,
include several of this kind, namely circulating antigen tests for LF (CFA) and
schistosomiasis (CCA/CAA), palpable nodules for onchocerciasis \citep{ngoumou1994} and the reported history of
eye worm (RAPLOA) for \textit{L.~loa} \citep{takougang2002}. Because both outcomes are driven by the same worm
burden, combining them allows more efficient use of the available data and borrows strength
across diagnostic types. This is valuable since, for LF, antigen surveys are far more
common than parasitological ones (Section~\ref{sec:mot_examples}). Serological tests, such
as Ov16 for onchocerciasis, instead detect antibodies that reflect cumulative exposure
rather than the current worm burden, and therefore fall outside this approach.

The count outcome $Y_{ij}$ follows the same conditional model as in the previous section,
with mean $\alpha_i \tilde W_{ij}$, so that $P(Y_{ij} > 0 \mid S(x_i))$ is given by
equation~\eqref{eq:prob_gr_zero}. When only the presence or absence of MF is recorded, as
in our LF application, $\alpha$ and $\nu$ enter the likelihood only through
$P(Y_{ij} = 0 \mid \tilde W_{ij})$ and are at best weakly separable, and we therefore adopt
the limit $\nu \to \infty$, under which $P(Y_{ij} > 0 \mid S(x_i))$ is given by
equation~\eqref{eq:prob_gr_zero_pois}. In this case $\alpha$ is the mean number of
detectable parasite units produced per mated female per unit of standardised material,
conflating biological output and measurement sensitivity (e.g.\ timing relative to
microfilarial periodicity), although differences in the volume of blood examined are
absorbed by $v_i$.

\begin{figure*}[t]
  \centering
  \includegraphics[width=\linewidth]{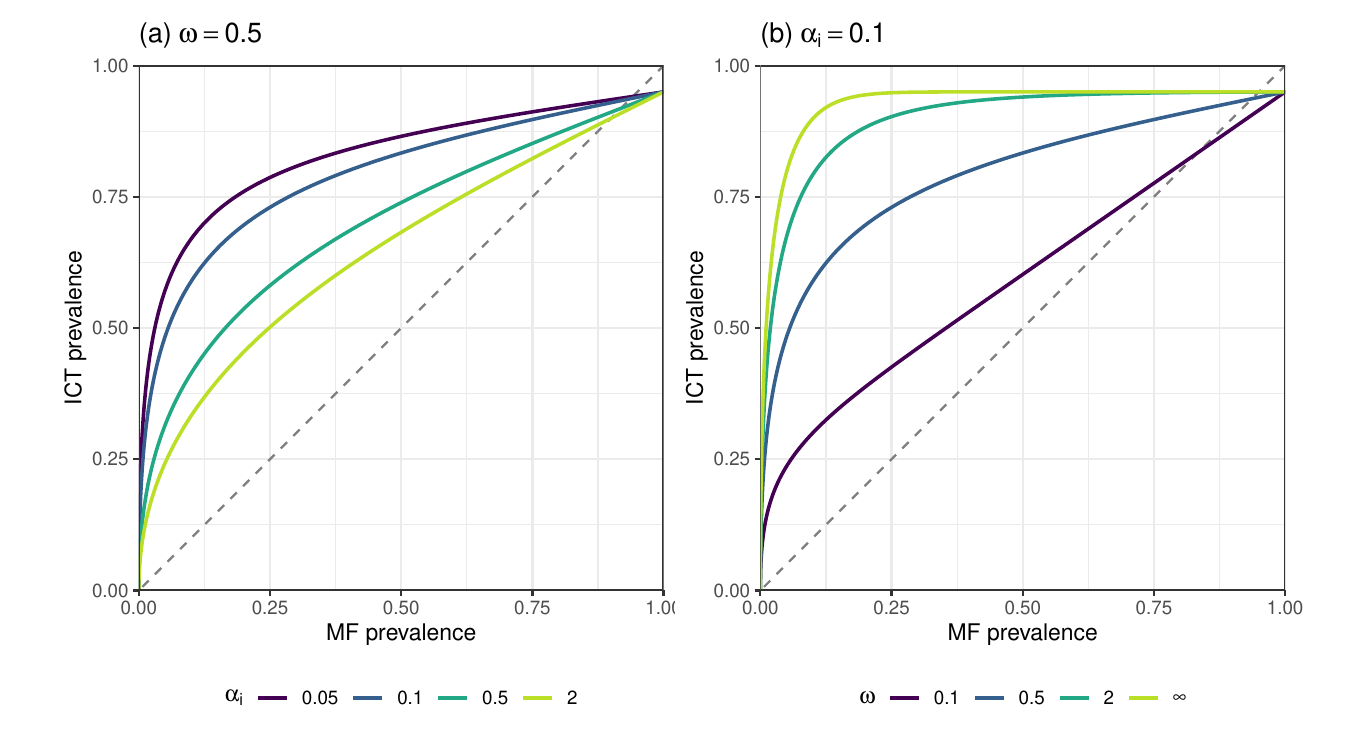}
  \caption{Functional relationship between microfilariae (MF) prevalence and
    immunochromatographic test (ICT) prevalence under the joint diagnostic model,
    with ICT sensitivity fixed at $\gamma = 0.97$.
    (a)~Effect of the mean number of detectable parasite units per mated female worm per
    sample, $\alpha_i$, with aggregation parameter $\omega = 0.5$ fixed.
    (b)~Effect of $\omega$, with $\alpha_i = 0.1$ fixed.
    The dashed line in each panel marks perfect agreement between the two diagnostics.}
  \label{fig:diagnostics_lf}
\end{figure*}

A positive binary diagnostic requires at least one adult parasite of the relevant type,
subject to the test sensitivity $\gamma \in (0,1]$. Circulating antigens are released by
worms of either sex, and an eye worm may be of either sex, so that these diagnostics depend
on the total burden $W^*_{ij}$, giving
\begin{equation}
\label{eq:pict}
\begin{split}
    P(Y^{\text{b}}_{ij} = 1 \mid S(x_i)) &= \gamma\, P(W^*_{ij} \geq 1 \mid S(x_i))\\
    &= \gamma \left\{1 - \left[\frac{\omega}{\omega + \mu_{ij}/p_f}\right]^\omega\right\}.
\end{split}
\end{equation}
Onchocercal nodules are instead formed mainly around female worms, so that for nodule
palpation $W^*_{ij}$ and $\mu_{ij}/p_f$ are replaced by $W_{ij}$ and $\mu_{ij}$.
Expression \eqref{eq:pict} assumes perfect specificity, which is reasonable for antigen
tests but less so for self-reported eye worm, for which a false-positive rate should be
added.

Conditionally on $(W_{ij}, M_{ij})$, the two outcomes $(Y_{ij}, Y_{ij}^b)$ are independent. When they are
obtained from different individuals, the joint likelihood therefore factorises across
diagnostic types given $S(x_i)$, and their association is induced entirely by the shared
mean burden and, through it, $S(x_i)$ (Figure~\ref{fig:dag}). When the same individual
takes both tests, the outcomes are also dependent through that individual's worms. Their
joint distribution remains in closed form since, assuming that the errors of the binary
test are independent of the count given the burden, a positive count implies
$W^*_{ij} \geq 1$, so that
$P(Y_{ij} > 0, Y^{\text{b}}_{ij} = 1 \mid S(x_i)) = \gamma\, P(Y_{ij} > 0 \mid S(x_i))$,
with the remaining cells following from the two marginal probabilities. Treating
co-sampled outcomes as independent given $S(x_i)$ is therefore an approximation.

For LF, the model implies a functional relationship between the MF prevalence
$p^{\text{c}}_{ij} = P(Y_{ij} > 0 \mid S(x_i))$, given by \eqref{eq:prob_gr_zero_pois}
when $\nu \to \infty$, and the antigen prevalence $p^{\text{b}}_{ij}$ in \eqref{eq:pict},
traced by letting $\mu_{ij}$ vary over $(0, \infty)$ (Figure~\ref{fig:diagnostics_lf}). A
smaller $\alpha_i$ means that a larger burden is needed for a given MF prevalence, so that
antigen prevalence lies further above it. A larger $\omega$ spreads the same mean burden
over more hosts with few worms, many of whom are antigen positive but MF negative, which
increases the non-linearity of the curve; under strong aggregation, infected hosts tend to
be positive on both tests and the two prevalences are close. Under density-dependent
aggregation \eqref{eq:omega-dd}, $\omega$ changes along the curve, and for $\xi < 1$ the
proportion of mated females falls at low burden, so that MF prevalence declines faster than
antigen prevalence as transmission falls. In the limit $\omega \to \infty$,
\begin{align}
\label{eq:curve_pois}
p^{\text{c}}_{ij} &= \left[1 - \exp\left\{-\mu_{ij}(1-p_f)/p_f\right\}\right] \nonumber\\
&\quad \times \left[1 - \exp\left\{-\mu_{ij}\left(1 - e^{-\alpha_i}\right)\right\}\right], \\
\label{eq:curve_pois_b}
p^{\text{b}}_{ij} &= \gamma\left[1 - \exp\left\{-\mu_{ij}/p_f\right\}\right].
\end{align}
In \eqref{eq:curve_pois}, as $\alpha_i \to \infty$, $p^{\text{c}}_{ij}$ tends to the probability that a host
harbours parasites of both sexes, so that, for a perfectly sensitive antigen test, antigen
prevalence exceeds MF prevalence even under perfect detection of MF.

\subsection{Accounting for the effect of mass drug administration}
\label{sec:mda_impact}
As explained in Section \ref{sec:intro}, MDA is the
main control strategy for helminthiases, with frequencies that depend on the infection and
its endemicity \citep{who2024, who2025lf}. Its impact is evaluated
through surveys conducted before and after treatment, which are seldom repeated at the same
locations and are typically targeted at areas of higher baseline prevalence. This confounding
by indication can severely bias estimates of the MDA effect when cumulative MDA exposure is
treated as an unconstrained covariate. \citet{giorgi2026dast} address this by constraining the
effect to decay exponentially, so that prevalence reverts to baseline in the absence of
further rounds. We apply this approach within the DSGM, where the decay acts on the burden or
its output rather than on prevalence.

Let $u_1 < \cdots < u_K$ denote the times of the MDA rounds. Following
\citet{giorgi2026dast}, the attenuation at location $x_i$ and time $t$ is
\begin{equation}
\label{eq:attenuation}
    r(x_i, t) = \prod_{m:\, u_m < t} \left[ 1 - \delta \exp\!\left(
    -\frac{t - u_m}{\kappa}\right) \right]^{I(x_i, u_m)},
\end{equation}
where $I(x_i, u_m) = 1$ if $x_i$ receives the $m$-th round and 0 otherwise,
$\delta \in (0, 1)$ is the immediate proportional reduction from a single round, and
$\kappa > 0$ governs the timescale of recovery. The reduction is multiplicative because treatment is assumed to kill each worm independently with
the same probability, so that males and females are thinned alike. Under the gamma Poisson
representation such thinning leaves the burden negative binomial with the same aggregation
parameter $\omega$ and scales only its mean, hence $p_f$ is unchanged.

How $r(x_i, t)$ affects the worm burden depends on the drug (Table~\ref{tab:ntds}). Albendazole, mebendazole
and praziquantel mainly kill adult worms, so that the mean female burden at time $t$ is
\begin{equation}
\label{eq:mu_t}
    \mu_{ij}(t) = \mu_{ij}\, r(x_i, t),
\end{equation}
where $\mu_{ij}$ is the baseline in \eqref{eq:log-wb}. The force of infection
interpretation of Section~\ref{sec:model} applies to $\mu_{ij}$, which describes the burden
at equilibrium in the absence of treatment, whereas $\mu_{ij}(t)$ is out of equilibrium and
recovers towards $\mu_{ij}$ at a rate governed by $\kappa$. Equation~\eqref{eq:foi} gives this recovery exactly. If a round at time $u$ removes a
fraction $\delta$ of the worms and the force of infection is unchanged, then
$\mu_{ij}(t) = \mu_{ij}\{1 - \delta \exp(-(t - u)/\tau)\}$, so that $\kappa$ can be identified
with the mean adult worm life span $\tau$ rather than a free timescale. This identification
holds only when the force of
infection is unaffected by treatment, and $\kappa$ will exceed $\tau$ wherever MDA also depletes
the environmental reservoir, since the force of infection is then itself reduced for a time and
recovery is correspondingly slower. Against onchocerciasis and
\textit{L.~loa}, ivermectin instead mainly clears MF and temporarily suppresses their
production, so that the detection rate at time $t$ is $\alpha_i(t) = \alpha_i\, r(x_i, t)$.
For LF, MDA combines albendazole with either ivermectin or diethylcarbamazine, the latter
being avoided where onchocerciasis is co-endemic, as in the countries considered here.
Diethylcarbamazine kills a proportion of the adult worms, whereas ivermectin with albendazole
acts mainly on MF, so separate decay functions can be applied to $\mu_{ij}$ and $\alpha_i$. When MDA acts on the burden,
\begin{equation}
\label{eq:prev_mda}
    p_{ij}(t) = \pi\!\left(\mu_{ij}(t);\, \omega, \alpha_i, \nu\right),
\end{equation}
where, under \eqref{eq:omega-dd}, $\omega = \omega_0\,\mu_{ij}(t)^{\xi}$ is evaluated at the
treated burden, whereas when MDA acts on output such as MF,
$p_{ij}(t) = \pi\{\mu_{ij};\, \omega, \alpha_i(t), \nu\}$.

\begin{figure}[t]
  \centering
  \includegraphics[width=\columnwidth]{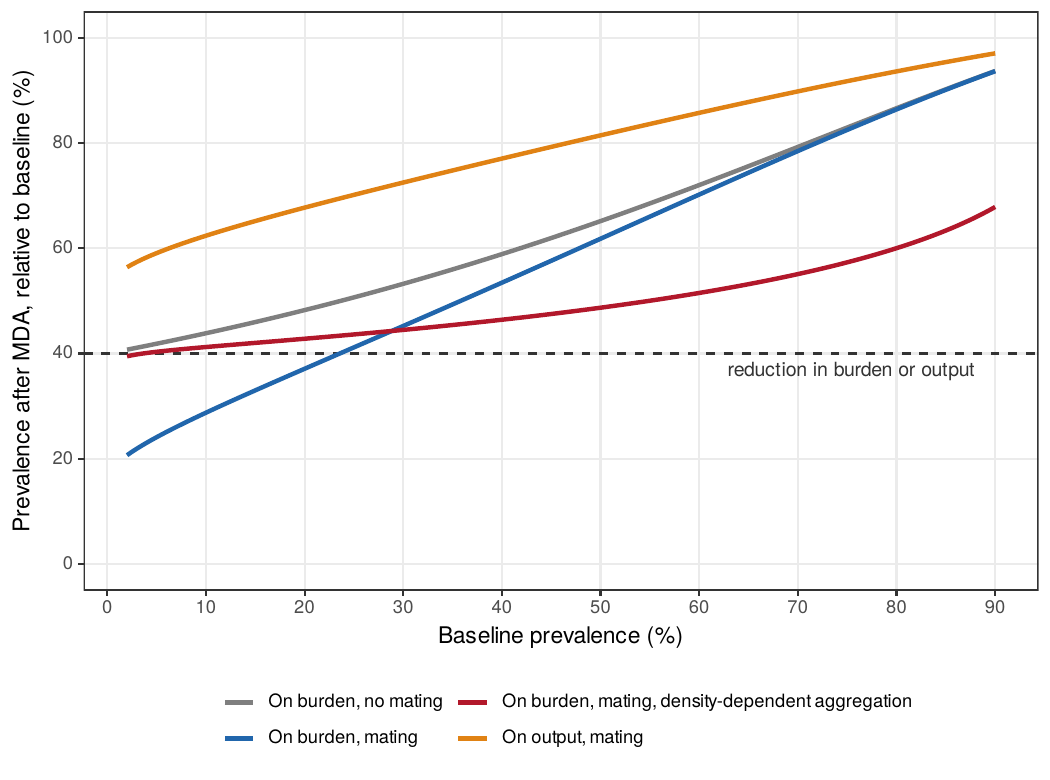}
  \caption{Prevalence immediately after a single MDA round with $\delta = 0.6$, relative to
    baseline, as a function of baseline prevalence ($\alpha_i = 1$, $p_f = 0.5$,
    $\nu \to \infty$). MDA acts on the mean burden without mating (grey), with mating and
    $\omega = 0.5$ (blue), or with mating and $\omega = \omega_0\,\mu^{0.75}$, with
    $\omega_0$ such that $\omega = 0.5$ at 40\% baseline prevalence (red); or on the output
    $\alpha_i$, with mating and $\omega = 0.5$ (orange). The dashed line shows the reduction
    in burden or output, $1 - \delta$.}
  \label{fig:mda_prev}
\end{figure}

Figure~\ref{fig:mda_prev} shows the prevalence immediately after a single round, relative to
baseline. Without mating and with constant $\omega$, prevalence is a concave function of the
mean burden, so that its relative reduction never exceeds that in the mean burden. With
mating, as the burden falls more infected hosts harbour worms of a single sex, which produce
no eggs or MF, so that at low endemicity prevalence falls by more than the mean burden.
Density-dependent aggregation concentrates the remaining worms in fewer hosts, which
increases the reduction in prevalence at moderate and high endemicity but, at low endemicity,
makes infected hosts more likely to harbour both sexes, so that the reduction becomes more
similar across levels of endemicity. This holds for $\xi < 1$, as in
Figure~\ref{fig:mda_prev}, whereas for $\xi > 1$ nearly all remaining females are mated at
low burden and the additional reduction due to mating disappears. When MDA acts on output
instead, prevalence falls by much less than the output, since hosts with mated females remain
likely to test positive. Aggregation is observed to rise after MDA, because surviving worms
are concentrated in untreated hosts and reinfection is faster in predisposed hosts
\citep{haswellelkins1988, walker2011}. Evaluating $\omega$ at the treated burden is an
approximation to these processes, rather than an effect of treatment on aggregation itself.
In all cases, the dependence of MDA impact on endemicity follows from the distribution of the
burden rather than being imposed on prevalence. This overcomes a key limitation of
\citet{giorgi2026dast}.

\subsection{Predictive targets}
\label{sec:pred_targets}

Because the DSGM describes the parasite burden as well as its detection, it supports a
richer set of predictive targets than geostatistical models that operate directly on the
observed diagnostic outcome. Targets defined on an observed outcome depend on the protocol
through $v_i$, and are therefore computed for a chosen reference protocol, with
standardisation factor $v_{\text{ref}}$ and detection rate
$\alpha_{\text{ref}} = \alpha / v_{\text{ref}}$, so that predictions at locations surveyed
under different protocols are placed on a common basis. Each target can be evaluated either
at the baseline burden $\mu_{ij}$, describing infection in the absence of treatment, or at
the burden $\mu_{ij}(t)$ in \eqref{eq:mu_t}, describing infection at time $t$ given the MDA
history. For ease of notation, we write all targets below in terms of $\mu_{ij}$.

The first class of targets concerns the diagnostic outcomes, conditionally on $S(x_i)$.
These include the mean intensity on the standardised scale,
$\mathrm{E}\{v_i Y_{ij} \mid S(x_i)\} = \alpha\,\tilde\mu_{ij}$, which does not depend on the
protocol, the prevalence under the reference protocol,
\begin{equation}
\label{eq:prev_ref}
    p^{\text{ref}}_{ij} = \pi(\mu_{ij};\, \omega, \alpha_{\text{ref}}, \nu),
\end{equation}
and the prevalence of infection in an intensity class $[a, b]$ on the standardised scale,
\begin{equation}
\label{eq:prev_class}
\begin{split}
    &P(a \leq v_{\text{ref}} Y_{ij} \leq b \mid S(x_i))\\
    &\quad = \sum_{w=0}^{\infty}
    P(\tilde W_{ij} = w)\, P\{a / v_{\text{ref}} \leq Z_w \leq b / v_{\text{ref}}\},
\end{split}
\end{equation}
where $Z_w$ is negative binomial with mean $\alpha_{\text{ref}}\, w$ and shape $\nu$. The
latter includes the prevalence of any intensity class, or of any union of classes, such as the
combined moderate and heavy intensity class that WHO uses to define the elimination of
soil-transmitted helminthiasis as a public health problem, and the heavy intensity class used
for schistosomiasis \citep{who2021}. When an alternative diagnostic is available
(Section~\ref{sec:joint_diag}), its prevalence \eqref{eq:pict} is a further target, for
example the antigen prevalence used to decide when MDA for LF can be stopped
\citep{who2025lf}.

The second class concerns the parasite burden itself. This includes the prevalence of
infection, $P(W^*_{ij} \geq 1 \mid S(x_i)) = 1 - [\omega/(\omega + \mu_{ij}/p_f)]^\omega$,
the mean total burden, $\mu_{ij}/p_f$, which can be compared directly with transmission
models parameterised in terms of mean worm burden \citep{truscott2019}, and, at baseline,
the relative force of infection between locations given in Section~\ref{sec:model}. 

Another predictive target that might be of interest is the sensitivity of the diagnostic under the reference protocol. Omitting the conditioning on $S(x_i)$ for brevity, this factorises as
\begin{equation}
\label{eq:sens}
\frac{p^{\text{ref}}_{ij}}{P(W^*_{ij} \geq 1)}
= \frac{P(\tilde W_{ij} \geq 1)}{P(W^*_{ij} \geq 1)}
\times \frac{p^{\text{ref}}_{ij}}{P(\tilde W_{ij} \geq 1)}.
\end{equation}
The first term is the probability that an infected host carries at least one mated female, which is below one because single-sex infections produce no eggs or MF. The second is the probability that a host with mated females yields a positive sample, which is below one because light infections may be missed. Both terms are smallest when infected hosts carry few worms, so that the behaviour of the sensitivity is governed by the mean number of worms per infected host,
\begin{equation}
\label{eq:worms_inf}
\mathrm{E}(W^*_{ij} \mid W^*_{ij} \geq 1) = \frac{\mu_{ij}/p_f}{1 - \left\{\omega/(\omega + \mu_{ij}/p_f)\right\}^{\omega}}.
\end{equation}
As transmission falls, this quantity depends on whether $\mu_{ij}/\omega$ tends to zero or to infinity. With constant $\omega$, or for $\xi < 1$, $\mu_{ij}/\omega = \mu_{ij}^{1-\xi}/\omega_0 \to 0$, the denominator in \eqref{eq:worms_inf} approaches $\mu_{ij}/p_f$, and infected hosts increasingly carry a single worm, so that the sensitivity declines. For $\xi > 1$, instead, $\mu_{ij}/\omega \to \infty$, the remaining infections become concentrated in few hosts carrying many worms, and the sensitivity increases at low burden.

\begin{figure*}[t]
    \centering
    \includegraphics[width=\linewidth]{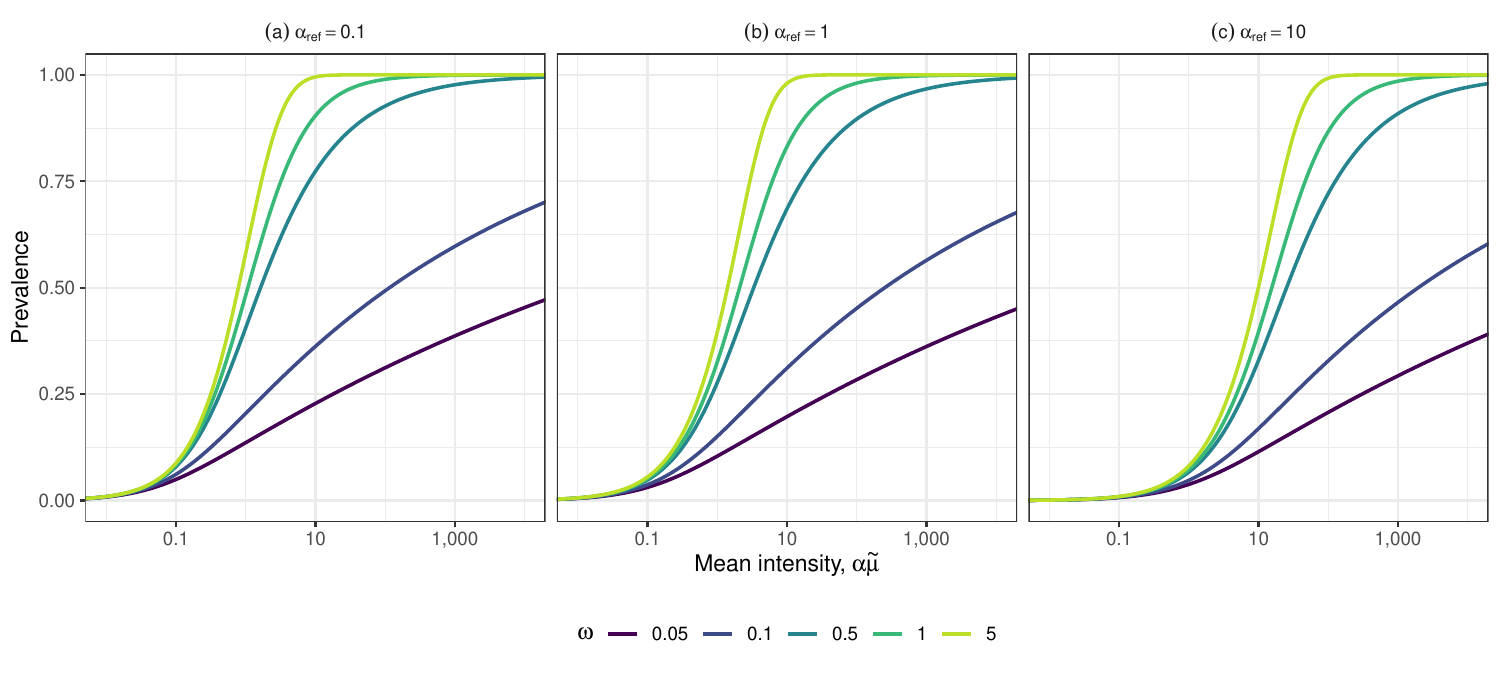}
    \caption{Intensity-prevalence relationship for three values of the detection rate per
    mated female worm $\alpha_{\text{ref}}$, with $v_{\text{ref}} = 1$ so that
    $\alpha = \alpha_{\text{ref}}$, and five values of the aggregation parameter $\omega$,
    under $\nu \to \infty$. Mean intensity $\alpha\,\tilde\mu_{ij}$ is on the horizontal
    axis, so that moving from panel~(a) to panel~(c) corresponds to a higher output per mated
    female worm and, for the same observed mean count, a smaller implied mean burden.}
    \label{fig:prev_intensity}
\end{figure*}

Because all these targets are functions of $\mu_{ij}$, the model also implies a specific
relationship between them. In particular, the intensity-prevalence curve, traced by
$\left(\alpha\,\tilde\mu_{ij},\; \pi(\mu_{ij};\, \omega, \alpha_{\text{ref}}, \nu)\right)$
for $\mu_{ij} > 0$, is fully determined by $\alpha$, $\omega$ (or $\omega_0$ and $\xi$),
$\nu$ and the reference protocol. Figure~\ref{fig:prev_intensity}
illustrates this curve for constant $\omega$ and $\nu \to \infty$. A larger $\alpha$ raises
both mean intensity and prevalence for a given burden, shifting the curves to the right,
while a smaller $\omega$ makes prevalence level off at low values as intensity increases,
since a few heavily infected individuals dominate the output while most remain negative.
Variability in output, governed by $\nu$, has little effect on the curve when
$\alpha_{\text{ref}}$ is large, since a host harbouring a mated female then rarely yields a
negative sample, but becomes more influential when $\alpha_{\text{ref}}$ is small, as in
panel~(a). In either case, $\nu$ also determines how spread out the positive counts are.

\section{Inference}
\label{sec:inference}

Let $\boldsymbol{\theta}$ denote the parameters of the conditional distribution of the
observed outcomes given $S(\cdot)$, comprising $(\beta_0, \boldsymbol{\beta},
\boldsymbol{\zeta}, \alpha, \omega, \nu)$, with $\omega$ replaced by $(\omega_0, \xi)$ under
density-dependent aggregation. When MDA effects are included, $\boldsymbol{\theta}$ is
extended by $(\delta, \kappa)$, or by one such pair for each of $\mu_{ij}$ and $\alpha_i$,
and, in the joint model, by the sensitivities $\gamma_k$ of any binary diagnostics that are
not fixed. The standardisation factors $v_i$ and the probability $p_f$ that a worm is female
are fixed. Let $\boldsymbol{\psi} = (\sigma^2, \phi)$ denote the covariance parameters of
$S(\cdot)$, and $\boldsymbol{\Theta} = (\boldsymbol{\theta}, \boldsymbol{\psi})$.

Throughout this section, all quantities of Section~\ref{sec:model}, including $\omega$,
$P(\tilde W_{ij} = w)$ and $p_{ij}$, are evaluated at the burden at the time of the survey,
$\mu_{ij}(t_i)$, and, when MDA acts on output, at $\alpha_i(t_i)$. The log-likelihood of the
data conditional on $S(\cdot)$ is
\begin{equation}
\ell(\boldsymbol{\theta}; S) = \sum_{i=1}^{n} \sum_{j=1}^{n_i} \log L_{ij},
\end{equation}
where $L_{ij}$ is the conditional probability mass function of the observed raw count for
individual $j$ in survey $i$,
\begin{equation}
\label{eq:lik_sth}
L_{ij} = \begin{cases}
1 - p_{ij}(t_i) & \text{if } Y_{ij} = 0, \\[4pt]
\displaystyle\sum_{w \geq 1} P(\tilde W_{ij} = w)\, \mathrm{NB}(Y_{ij};\, \alpha_i w, \nu) & \text{if } Y_{ij} > 0,
\end{cases}
\end{equation}
with $p_{ij}(t_i)$ the probability of a positive count in \eqref{eq:prev_mda}, which
reduces to \eqref{eq:prob_gr_zero} in the absence of MDA, and $\mathrm{NB}(\cdot\,; m, \nu)$
the negative binomial probability mass function with mean $m$ and shape $\nu$. The
conditional distribution of a positive count is then
$f(y \mid Y_{ij} > 0, S(x_i)) = L_{ij}/p_{ij}(t_i)$, for $y = 1, 2, \ldots$ In the joint
model of Section~\ref{sec:joint_diag}, each binary response $Y^{\text{b}}_{ij}$ contributes
a Bernoulli term with success probability \eqref{eq:pict}, treating outcomes
from the same individual as conditionally independent given $S(x_i)$, which is an
approximation at co-sampled sites.

Let $\mathbf{S}$ denote the vector of values of $S(\cdot)$ at the distinct 
locations $x_1, \ldots, x_{n^*}$, where $n^* \le n$. The marginal likelihood is
\begin{equation}
L(\boldsymbol{\Theta}) = \int \exp\!\left\{\ell(\boldsymbol{\theta}; \mathbf{S})\right\}
\mathcal{N}(\mathbf{S};\,\mathbf{0},\Sigma(\boldsymbol{\psi}))\,\mathrm{d}\mathbf{S},
\end{equation}
where $\mathcal{N}(\mathbf{S};\,\mathbf{0},\Sigma(\boldsymbol{\psi}))$ is the multivariate
normal density with mean zero and covariance matrix $\Sigma(\boldsymbol{\psi})$, whose
$(k,l)$-th element is $\sigma^2\rho(\|x_k - x_l\|;\phi)$. This integral is analytically
intractable, and we approximate it by Monte Carlo maximum likelihood (MCML), as follows. Multiplying and
dividing the integrand by the conditional density
$f(\mathbf{S} \mid \mathbf{Y};\boldsymbol{\Theta}_0)$ at a fixed value
$\boldsymbol{\Theta}_0 = (\boldsymbol{\theta}_0, \boldsymbol{\psi}_0)$, and using
$f(\mathbf{S} \mid \mathbf{Y};\boldsymbol{\Theta}_0) \propto
\exp\{\ell(\boldsymbol{\theta}_0;\mathbf{S})\}\,
\mathcal{N}(\mathbf{S};\mathbf{0},\Sigma(\boldsymbol{\psi}_0))$, gives
\begin{equation}
\label{eq:mcml_identity}
L(\boldsymbol{\Theta}) = L(\boldsymbol{\Theta}_0)\;
   \mathrm{E}_{\boldsymbol{\Theta}_0}\!\left[
   \frac{\exp\{\ell(\boldsymbol{\theta}; \mathbf{S})\}\,
         \mathcal{N}(\mathbf{S};\mathbf{0},\Sigma(\boldsymbol{\psi}))}
        {\exp\{\ell(\boldsymbol{\theta}_0; \mathbf{S})\}\,
         \mathcal{N}(\mathbf{S};\mathbf{0},\Sigma(\boldsymbol{\psi}_0))}
   \right],
\end{equation}
where the expectation is with respect to
$f(\mathbf{S} \mid \mathbf{Y};\boldsymbol{\Theta}_0)$. Approximating this expectation using $B$ samples
$\mathbf{S}^{(1)}$, $\ldots$, $\mathbf{S}^{(B)}$ drawn from this distribution, and dropping
$\log L(\boldsymbol{\Theta}_0)$, which does not depend on $\boldsymbol{\Theta}$, gives the
Monte Carlo log-likelihood \citep{geyer1994}
\begin{equation}
\tilde{\ell}(\boldsymbol{\Theta}) = \log \frac{1}{B}
\sum_{b=1}^{B}
\frac{\exp\{\ell(\boldsymbol{\theta}; \mathbf{S}^{(b)})\}\,
      \mathcal{N}(\mathbf{S}^{(b)};\mathbf{0},\Sigma(\boldsymbol{\psi}))}
     {\exp\{\ell(\boldsymbol{\theta}_0; \mathbf{S}^{(b)})\}\,
      \mathcal{N}(\mathbf{S}^{(b)};\mathbf{0},\Sigma(\boldsymbol{\psi}_0))}.
\end{equation}
The estimate $\hat{\boldsymbol{\Theta}}$ maximises $\tilde{\ell}(\boldsymbol{\Theta})$, minus
a penalty on any weakly identified parameters, such as $\alpha$, $\nu$, $\delta$ and
$\kappa$ (Sections~\ref{sec:model} and \ref{sec:mda_impact}), which plays the role of an
informative prior in a Bayesian analysis. The procedure is repeated with
$\boldsymbol{\Theta}_0 = \hat{\boldsymbol{\Theta}}$ until the estimates stabilise. Samples
of $\mathbf{S}$ are obtained using Stan \citep{stan2023}, which employs the No-U-Turn Sampler
\citep{hoffman2014}, a variant of Hamiltonian Monte Carlo \citep{neal2011}, and
$\tilde{\ell}$ is maximised using automatic differentiation in the Template Model Builder
\citep{kristensen2016}. Standard errors are obtained from the negative Hessian of the
penalised objective function at $\hat{\boldsymbol{\Theta}}$.

Neither $p_{ij}(t_i)$ nor the probability of a positive count in \eqref{eq:lik_sth} has a
closed form, but both are sums over the number of mated females and can be evaluated exactly
at moderate cost. The two negative binomial probability mass functions in \eqref{eq:mated},
with means $\mu_{ij}(t_i)$ and $\mu_{ij}(t_i)/p_f$, are computed by the recursion
$P(W = w) = P(W = w-1)\,\{(w - 1 + \omega)/w\}\,m/(m + \omega)$ for a negative binomial
variable $W$ with mean $m$. For $p_{ij}(t_i)$, we truncate the sum at $w_{\max}$, the burden
beyond which the negative binomial probabilities are negligible at the largest plausible
value of $\mu_{ij}(t_i)$, and assign the remaining probability $P(\tilde W_{ij} > w_{\max})$
to the term at $w_{\max} + 1$. Since $(1 + \alpha_i w/\nu)^{-\nu}$ decreases with $w$, the
error is at most $P(\tilde W_{ij} > w_{\max})(1 + \alpha_i (w_{\max}+1)/\nu)^{-\nu}$. For a
positive count $y$, the sum must also cover the number of mated females needed to produce
$y$, and we therefore extend it to $w_{\max} + \lceil y v_i/\alpha_{\text{lo}} \rceil$,
where $\alpha_{\text{lo}}$ is a lower bound for $\alpha$, set to a third of its current
value and checked after fitting. Within the Monte Carlo likelihood, the sums for all samples
of $\mathbf{S}$ at a given location are computed together, with analytic
derivatives, so that the memory required does not grow with the length of the sums.
Moment-matched approximations of the positive counts are faster to evaluate and can provide
initial values, but they can produce biased parameter estimates, as we describe in
Appendix~\ref{app:snb}.

\subsection{Assessing model calibration}
\label{sec:calibration}

Because the likelihood \eqref{eq:lik_sth} separates the probability of a positive count,
$p_{ij}(t_i)$, from the distribution of the positive counts,
$f(\cdot \mid Y_{ij}>0, S(x_i))$, and an overall assessment can mask miscalibration in
either, we assess the two separately. We withhold all surveys at a set of test locations
$\mathcal{D}_A$, fit the model to the remaining locations $\mathcal{D}_B$, and predict
$S(x_i)$ for $x_i \in \mathcal{D}_A$ conditionally on the data in $\mathcal{D}_B$. Our view is that the creation of the test locations should mirror the intended use of the geostatistical model. Where the aim is
prediction in an area with no data, such as an adjacent district or a neighbouring
country, we withhold spatially coherent blocks, so that the test locations sit as far from
the data as they would in practice. Where the aim is prediction within a surveyed region, as
in Section~\ref{sec:sth_kenya_app}, we sample test locations at random subject to a minimum
separation, so that they do not borrow strength from one another. In either case we repeat
the split several times.

For prevalence, we compare at each test location the empirical proportion of positive
outcomes with the average of the predicted probabilities $\hat{p}_{ij}(t_i)$ from
\eqref{eq:prev_mda}, evaluated at each individual's covariates and at the protocol and MDA
history of location $x_i$. For the positive counts, we use the non-randomized probability
integral transform (PIT) \citep{czado2009}, which accounts for the discreteness of the
counts. For each held-out individual with $Y_{ij} > 0$, let $\hat{F}_j$ and $\hat{F}_j^-$
denote the fitted cumulative distribution function of $f(\cdot \mid Y_{ij}>0, S(x_i))$ at
$Y_{ij}$ and $Y_{ij} - 1$, averaged over the predictive samples of $S(x_i)$, with
$\hat{F}_j^- = 0$ when $Y_{ij} = 1$, and define, for $u \in [0,1]$,
\begin{equation}
\label{eq:npit}
    F(u \mid Y_{ij}) =
    \begin{cases}
        0, & u \le \hat{F}_j^-, \\[2pt]
        \dfrac{u - \hat{F}_j^-}{\hat{F}_j - \hat{F}_j^-}, & \hat{F}_j^- < u < \hat{F}_j, \\[4pt]
        1, & u \ge \hat{F}_j.
    \end{cases}
\end{equation}
The average of $F(u \mid Y_{ij})$ over all such individuals and test sets, $\bar{F}(u)$, is
the average non-randomized PIT (AnPIT) curve, which lies close to the identity line under
correct calibration. Departures above the line indicate that the model over-predicts the
positive counts, and departures below it that it under-predicts them.

\section{Applications}
\label{sec:applications}

\subsection{Mapping prevalence and intensity for hookworm in Kenya}
\label{sec:sth_kenya_app}

In this analysis, the outcome is obtained from duplicate Kato-Katz thick smears prepared
with the standard $41.7$\,mg template. We denote by $Y_{ij}$ the total number of hookworm
eggs counted across the two smears read for individual $j$ at location $x_i$, with
corresponding EPG value $v_i Y_{ij}$, where $v_i = 1000/(41.7\,k_i)$ and $k_i$ is the
number of smears read. All surveys in the data followed the duplicate protocol, so that
$v_i = 12$ throughout, and every recorded EPG value is accordingly a multiple of 12. 
The data comprise 77,448 children aged 5 to 14 years, examined in 587 school surveys carried out at 145 schools between 2012 and 2018. Almost every school was visited repeatedly, with a median
of four surveys per school and only one school surveyed on a single occasion, whilst the number of surveys in a year ranged from 17 to 144. The number of children examined per survey ranged
from 61 to 300, with a median of 105. Mass drug administration coverage is recorded annually from 2013 to 2023.

To account for the impact of MDA, we follow the approach described in
Section~\ref{sec:mda_impact}. Because survey and treatment times are available only as
calendar years, the data identify $\delta$ and $\kappa$ mainly through their combination,
and we introduce penalties to aid identifiability. The penalty on $\delta$ is a
$\text{Beta}(66.9, 11.8)$ density, with mean 0.85 and standard deviation 0.04, matching the
uncertainty in the egg reduction rate of single dose albendazole against hookworm
\citep{moser2017}, lowered to allow for incomplete coverage. The penalty on $\kappa$ is a
weakly informative lognormal density, $\log(\kappa) \sim \mathcal{N}(\log 5, 1)$. We also
penalise the shape of the egg output multiplier, $\log(\nu) \sim \mathcal{N}(\log 0.8,
0.5^2)$, centred on the value used by \citet{truscott2019}, while $\alpha$ is estimated
without a penalty.

\begin{table}[t]
\centering
\caption{Parameter estimates (with 95\% confidence intervals) for the doubly stochastic geostatistical model (DSGM) intensity model
fitted to the hookworm survey data from Western Kenya, for children aged 5 to 14 years. The
parameter $\alpha$ is the mean number of eggs per gram of faeces produced per mated female
worm, and $\nu$ is the shape of the egg output multiplier.}
\label{tab:DSGM_results}
\begin{tabular}{lc}
\hline
Parameter & Estimate and 95$\%$ CI \\
\hline
\multicolumn{2}{l}{\textit{Worm burden process}} \\
$\beta_0$ & $-2.082$ [$-2.340$, $-1.823$] \\
$\alpha$ & $120.621$ [$91.867$, $158.376$] \\
$\nu$ & $0.616$ [$0.526$, $0.721$] \\[4pt]
\hline\\[-6pt]
\multicolumn{2}{l}{\textit{Spatial process}} \\
$\sigma^2$ & $2.173$ [$1.300$, $3.634$] \\
$\phi$ & $18.311$ [$10.142$, $33.057$] \\[4pt]
\hline\\[-6pt]
\multicolumn{2}{l}{\textit{Aggregation process}} \\
$\omega_0$ & $0.266$ [$0.140$, $0.504$] \\
$\xi$ & $0.763$ [$0.637$, $0.913$] \\[4pt]
\hline\\[-6pt]
\multicolumn{2}{l}{\textit{Impact of MDA}} \\
$\delta$ & $0.933$ [$0.897$, $0.969$] \\
$\kappa$ & $4.726$ [$3.921$, $5.696$] \\
\hline
\end{tabular}
\end{table}

\begin{table*}[t]
\centering
\caption{Parameter estimates (with 95\% confidence intervals) for the decay-adjusted spatio temporal (DAST) models fitted
separately to the any-intensity, light-intensity, moderate-intensity, and heavy-intensity
dichotomised hookworm outcomes from the Western Kenya survey data, for children aged 5 to 14
years. Each column corresponds to an independently fitted model on the respective binary
outcome.}
\label{tab:dast_results_bands}
\small
\begin{tabular}{lcccc}
\hline
Parameter & Any infection & Light & Moderate & Heavy \\
\hline
$\tilde\beta_0$ & $-3.261$ [$-3.310$, $-3.212$] & $-3.229$ [$-3.271$, $-3.187$] & $-2.979$ [$-3.659$, $-2.298$] & $-4.347$ [$-5.061$, $-3.633$] \\[4pt]
$\tilde\sigma^2$ & $2.703$ [$1.513$, $4.829$] & $2.226$ [$1.454$, $3.409$] & $38.433$ [$3.546$, $416.5$] & $23.792$ [$1.789$, $316.5$] \\
$\tilde\phi$ & $22.103$ [$11.589$, $42.158$] & $16.675$ [$10.108$, $27.506$] & $724.992$ [$63.576$, $8267.5$] & $938.193$ [$67.550$, $13030$] \\[4pt]
\hline\\[-6pt]
\multicolumn{5}{l}{\textit{Impact of MDA}} \\
$\tilde\delta$ & $0.932$ [$0.884$, $0.961$] & $0.934$ [$0.888$, $0.962$] & $0.864$ [$0.770$, $0.923$] & $0.858$ [$0.760$, $0.920$] \\
$\tilde\kappa$ & $4.280$ [$3.642$, $5.030$] & $4.486$ [$3.831$, $5.252$] & $4.517$ [$1.212$, $16.832$] & $0.696$ [$0.165$, $2.946$] \\
\hline
\end{tabular}
\end{table*}

The DSGM parameter estimates are reported in Table~\ref{tab:DSGM_results}. Under the estimated
impact function, a single MDA round reduces the mean worm burden by about 76\% one year later,
leaving it at about 24\% of its pre-MDA level, and the reduction falls to 5\%, so that the mean
worm burden recovers to 95\% of its pre-MDA level, after approximately
$\hat\kappa\log(\hat\delta/0.05)\approx 13.8$ years. The estimate $\hat\kappa = 4.726$ years exceeds the two year adult worm life span used in the
hookworm model of \citet{truscott2016}, although it is close to the three to four years they
report for hookworm from \citet{anderson1992}. Some excess over $\tau$ is expected in any
case, since treatment removes the egg output that rebuilds the burden as well as the worms,
and recovery after treatment is slower where transmission is less intense
\citep{truscott2016}, as in the study area considered here. The
estimate $\hat\delta = 0.933$ is harder to reconcile, lying above the upper 97.5\% quantile of the
Beta penalty. One reason may be that the MDA history is a proxy for actual drug intake,
compiled at area level rather than for individual children, so that unrecorded rounds would be
absorbed by those that were actually recorded \citep{zoerhoff2023}.

The estimate $\hat\alpha$ is the mean EPG per mated female worm and so does not depend on the
number of smears read. Under the duplicate protocol it implies an expected raw count of
$\hat\alpha/12 \approx 10$ eggs per mated female across both smears. This is consistent with
the model of \citet{coffeng2015}, in which egg production is 200 EPG per female worm in the
absence of density dependence and the total output of a host saturates at between 1000 and
2000 EPG. Averaged over the distribution of mated females implied by the fitted model here, this gives
roughly 90 to 120 EPG per mated female. Deviations from this mean can nevertheless be
substantial, since $\hat\nu < 1$ implies large variation in output between hosts with the same
number of mated females, so that heavily infected individuals generate raw counts in the
hundreds of eggs, consistent with the heavy tailed EPG distributions documented in Kato-Katz
survey data \citep{kazienga2023}. Here our approach departs from transmission modelling, where
density dependence in fecundity is treated as the principal regulator of worm burden
\citep{truscott2016} and represented explicitly, with its parameters fixed or given strongly
informative priors. We instead hold $\alpha$ constant, so that $\hat\alpha$ is an average over
the burdens present in the data rather than a maximum output per female, a simplification
justified at the low burdens seen here, as argued in Section~\ref{sec:lit_tm}.

The positive estimate of $\xi$
supports the expected direction of density dependence \citep{kura2022}, with aggregation
decreasing (larger $\omega$) as the mean worm burden increases. Considering the estimates of
both $\hat\beta_0$ and $\hat\sigma^2$, the mean female worm burden in the absence of MDA
varies roughly between 0.007 and 2.2 worms across locations, over which the aggregation
parameter $\hat\omega_0\,\mu_{ij}^{\hat\xi}$ ranges from approximately 0.006 at the
lowest burden locations to around 0.5 at the highest. This range is broadly compatible with
individual level hookworm aggregation parameters reported elsewhere (0.03 to 0.08 in
\citet{truscott2016}; 0.257 in \citet{kazienga2023}).

We then compare the DSGM against the decay-adjusted spatio-temporal (DAST) model of
\citet{giorgi2026dast}. Since DAST models prevalence directly and has no representation of
worm burden or egg-count intensity, it can only be applied to dichotomised outcomes. To
provide a comparison that spans the full range of programmatically relevant targets, we
therefore fit four separate DAST models, each to a differently dichotomised version of the
EPG outcome, following the WHO classification of infection intensity for hookworm
\citep{who2024}. WHO defines light-intensity hookworm infection as
1 to 1999 EPG, moderate-intensity as 2000 to 3999 EPG, and heavy-intensity as $\geq 4000$ EPG.
On the raw count scale of the duplicate protocol, these classes correspond to 1 to 166,
167 to 333, and at least 334 eggs across the two smears. In addition to these three
intensity classes we also consider the prevalence of infection of any intensity, defined by
$P(Y_{ij} > 0 \: | \: S(x_i))$ (see Section~\ref{sec:pred_targets}). For each intensity
class (any, light, moderate, heavy), defined by its associated interval $[a, b]$, we define
the binary outcome $\tilde{Y}_{ij}=1$ if $a \leq v_i Y_{ij} \leq b$ and $\tilde{Y}_{ij}=0$
otherwise, and fit a DAST model of the form
\begin{align}
\label{eq:dast_model}
\text{logit}\{\tilde{p}^*(x_i)\} &= \tilde\beta_{0} + \tilde{S}(x_i), \nonumber \\
\tilde{p}(x_i, t_i) &= \tilde{p}^*(x_i) \nonumber\\
&\quad \times \prod_{m:\, u_m < t_i}
\left[1 - \tilde\delta e^{-(t_i - u_m)/\tilde\kappa}\right]^{I(x_i, u_m)},
\end{align}
where $\tilde{p}^*(x_i)$ is the baseline prevalence in the absence of MDA, $\tilde\beta_{0}$
is an intercept on the logit scale, and $\tilde{S}(x_i)$ is a stationary Gaussian process
analogous to $S(x_i)$ in the DSGM. The parameters $\tilde{\delta}$ and $\tilde{\kappa}$ play
the same role as $\delta$ and $\kappa$ in the DSGM, but act directly on prevalence rather
than on the latent worm burden. We fit this model separately to each of the four
dichotomised outcomes. Crucially, each of the four models carries its own separate set of
spatial and MDA parameters, estimated independently from the corresponding dichotomised
outcome; the DSGM, by contrast, delivers all four targets from a single fitted model, as
each is an analytic function of the shared latent worm burden process. For the DSGM, the
probability of each class is evaluated at the reference protocol $v_{\text{ref}} = 12$, which
coincides with the protocol used in all surveys considered here, by summing the predictive distribution of
the raw count over the values $y$ satisfying $a \le v_{\text{ref}}\,y \le b$. As in
\citet{giorgi2026dast}, each DAST model is fitted via Monte Carlo maximum likelihood, and the
MDA decay parameters are regularised using the same penalties on $\delta$ and $\kappa$
described above for the DSGM.

\begin{figure*}[t]
    \centering
    \includegraphics[width=1\linewidth]{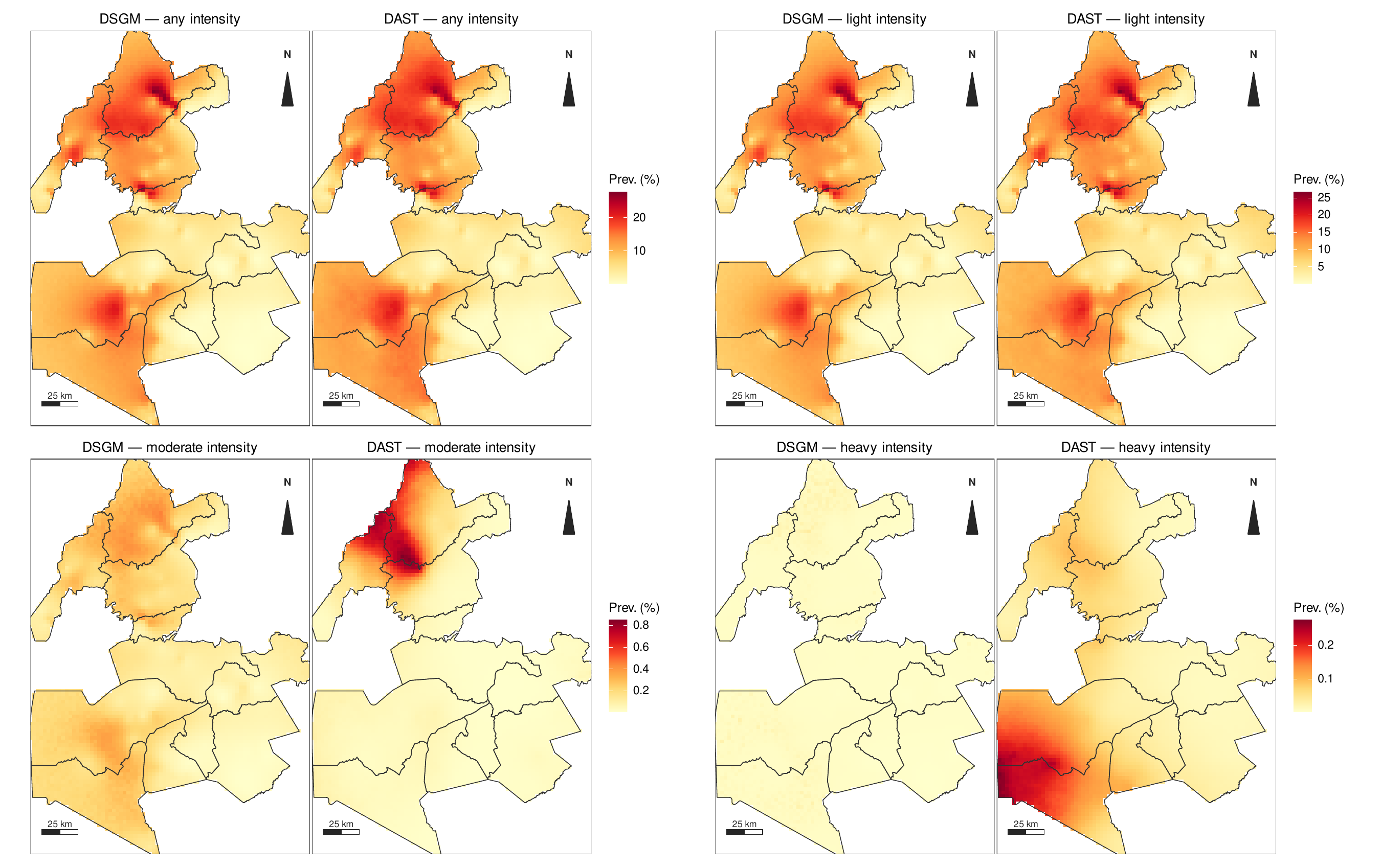}
    \caption{Predictions of hookworm prevalence over a 2.5 by 2.5 km regular grid covering
    the study area, from the doubly stochastic geostatistical model (DSGM, left panel of each
    pair) and the decay-adjusted spatio-temporal (DAST) model (right panel of each pair), for
    any-intensity infection and for the light, moderate, and heavy WHO intensity bands. DSGM
    predictions refer to the duplicate Kato-Katz protocol. See the main text for more
    details.}
    \label{fig:compare_dsgm_dast}
\end{figure*}

\begin{figure*}[t]
    \centering
    \begin{subfigure}[b]{0.49\textwidth}
        \centering
        \includegraphics[width=\linewidth, height=7cm, keepaspectratio]{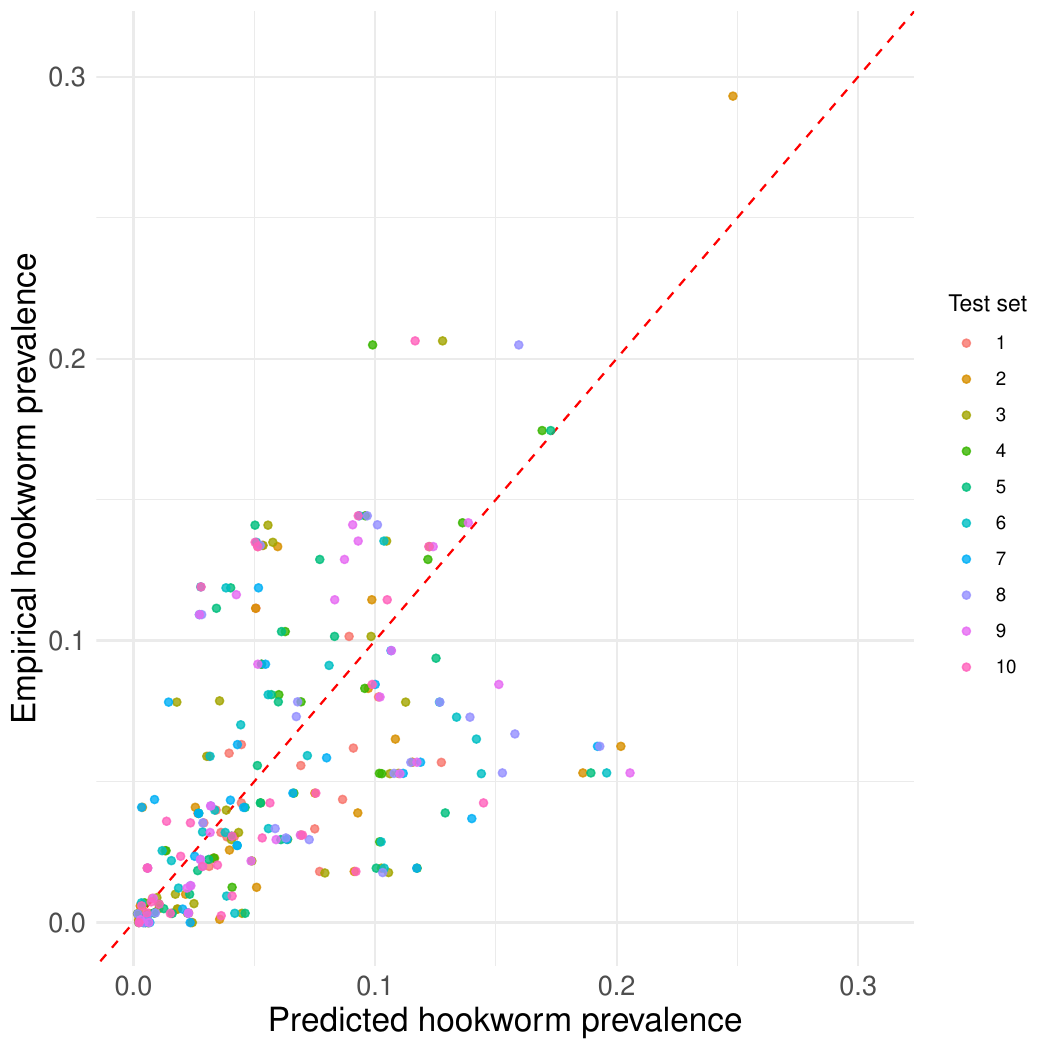}
        \caption{}
        \label{fig:hk_zero}
    \end{subfigure}
    \hfill
    \begin{subfigure}[b]{0.49\textwidth}
        \centering
        \includegraphics[width=\linewidth, height=7cm, keepaspectratio]{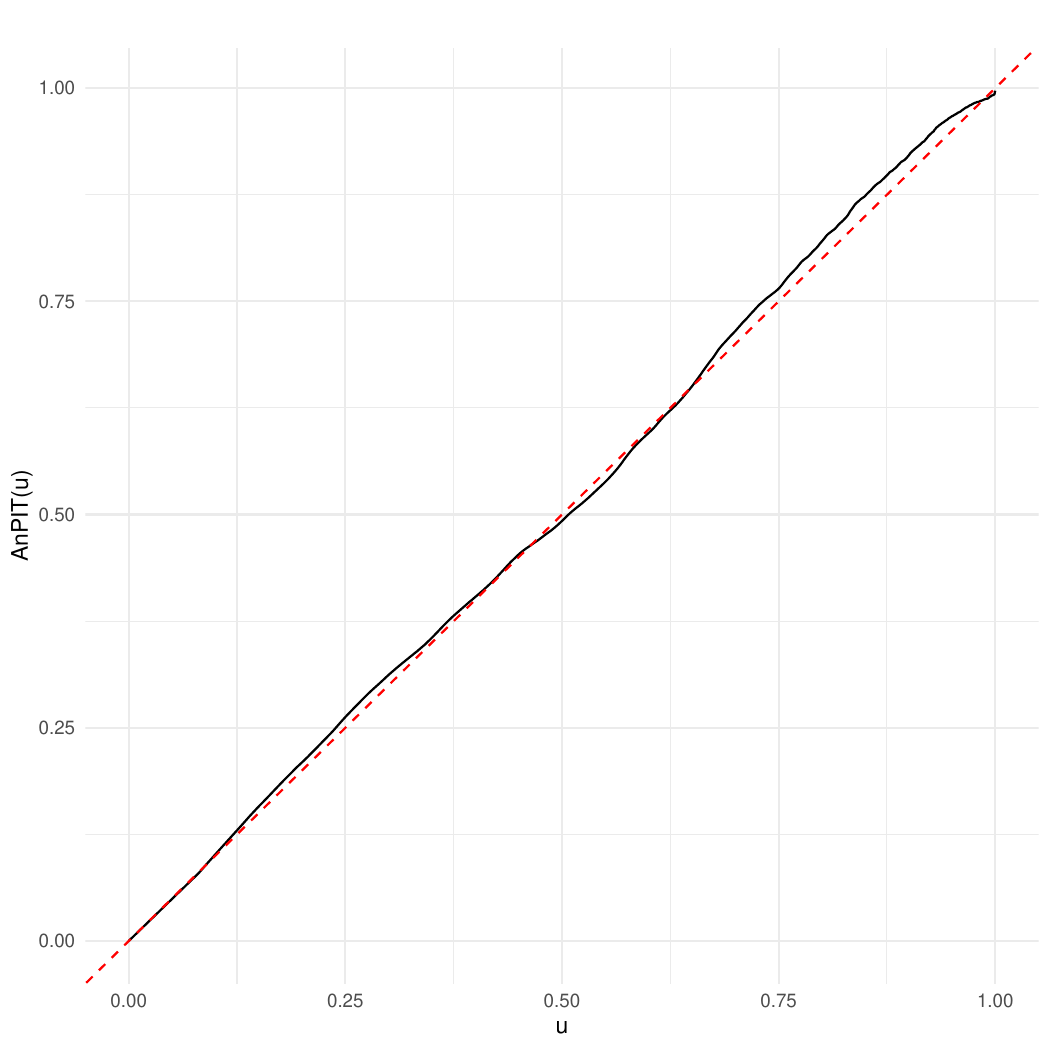}
        \caption{}
        \label{fig:hk_anpit}
    \end{subfigure}
    \caption{Calibration diagnostics for the hookworm doubly stochastic geostatistical model
    (DSGM): (a) empirical against predicted hookworm prevalence; (b) curve of the average
    non-randomized probability integral transform (AnPIT) for the non-zero raw egg counts
    distribution. In panel (a) the points are coloured according to their corresponding test
    set. In panel (b) the AnPIT curve is the average of the resulting AnPIT curves from the 10
    test sets.}
    \label{fig:hk_validation}
\end{figure*}

Table~\ref{tab:dast_results_bands} reports the estimates for the four DAST models. For the
``any'' and ``light'' outcomes, both the spatial and the MDA parameters are close to those of
the DSGM. The two reduction parameters agree even though $\tilde\delta$ acts on prevalence and $\delta$ on worm burden. This reflects the low endemicity of the study area, where
reduced mating and increased aggregation bring the relative reduction in prevalence close
to that in burden (Figure~\ref{fig:mda_prev}). For the moderate and heavy outcomes, the spatial variance and range are implausibly large with extremely wide intervals, $\tilde\delta$ lies at the centre of the penalty, and $\tilde\kappa$ is either poorly determined or, for heavy infection, implausibly short. This follows from the dichotomisation, since higher thresholds leave increasingly sparse binary outcomes carrying little information on either the spatial
structure or the impact of MDA. The DSGM avoids this, since all classes derive from the same
worm burden surface, informed by the full egg count distribution.

Figure~\ref{fig:compare_dsgm_dast} compares the predicted surfaces from the DSGM and the DAST
models across the four infection classes. For infection of any intensity and for light
intensity infection, where prevalence is not too low, the DSGM and DAST predictions are
largely comparable. In this regime, the number of individuals classified as positive under
either class remains large enough that the dichotomised outcome still carries reasonable
information about the spatial process, so little is lost by discarding the egg count
magnitude. However, for the moderate and heavy intensity classes, the DAST predictions
display extensive areas of relatively higher prevalence that are not present in the
corresponding DSGM surfaces. In light of the weak identifiability of the spatial process
parameters identified above, these features are unlikely to reflect genuine localised
concentrations of higher intensity infection. They are better understood as an artefact of
fitting a spatial model to a sparse dichotomised outcome, with the inflated variance and
range parameters propagating into the predictive surface. In summary, DSGM and DAST tend to
agree when prevalence is not low, but as the target class becomes rarer, retaining intensity
data and modelling it through the DSGM offers a clear advantage over analysing dichotomised
outcomes separately.

Finally, we assess the calibration of the DSGM under a scenario in which the objective is to
infer the spatial surface of hookworm risk within the study area. Following the approach
described in Section~\ref{sec:calibration}, the test set $\mathcal{D}_A$ is built by randomly
selecting 20\% of the locations in the original data set, subject to a minimum pairwise
separation of 5\,km, repeating this procedure 10 times. Figure~\ref{fig:hk_validation}
summarises the resulting calibration diagnostics, with the AnPIT curve in panel~(b) obtained
by averaging across the 10 test sets. Panel~(a) shows no evidence of systematic over- or
under-prediction of prevalence, and in panel~(b) the AnPIT curve for the positive counts shows
no visible departure from the identity line, indicating that the predictive distribution of
the egg counts among infected individuals is well calibrated. This is especially important for the prevalence of moderate and heavy intensity infection,
which depends on the upper tail of the distribution of the counts and for which the DAST
results cannot be relied upon.

\subsection{Joint modelling of antigenaemia and microfilariae to map lymphatic filariasis prevalence in West Africa}
\label{sec:lf_ghana_app}

The LF data, unlike the hookworm data, report only the number of individuals testing positive out
of the number examined at each location, so both diagnostics, based on the joint model of
Section~\ref{sec:joint_diag}, enter the likelihood as binomial outcomes, with $Y_{ij} = 1$ if at
least 1 MF is detected and 0 otherwise, and $Y^{\text{b}}_{ij} = 1$ if the ICT is positive and 0
otherwise. The volume of blood examined varies across the MF surveys, and in a few cases
between surveys carried out at the same location. Following Section~\ref{sec:model}, we set
$v_i = 20/b_i$, where $b_i$ is the volume in microlitres examined in survey $i$, so that
$v_i Y_{ij}$ is the count standardised to a 20 microlitre smear and $\alpha_i = \alpha/v_i$ is
the corresponding detection rate per female worm. The reference volume of 20 microlitres is
the most frequently used protocol and applies to 267 of the 292 MF surveys, so that $v_i = 1$
for those, whilst the remaining 15, 6 and 4 surveys examined 100, 1000 and 2000 microlitres.
With this convention $\alpha$ is the detection rate per female worm in a 20 microlitre thick
blood smear. For the ICT, we fix its sensitivity at $\gamma = 0.97$ \citep{irvine2016}.

Without individual counts, the binomial data carry little information on the aggregation
parameter $\omega$, which matters here because, under mating, $\omega$ determines how far MF
prevalence falls below antigen prevalence. Before fitting the full model, we therefore compared
the observation model with and without the mating step over a grid of values of $\omega$.
Dropping mating may appear at odds with the biology, which mathematical modellers might regard as
essential. However, as noted in Section~\ref{sec:model}, the two mechanisms converge as the worm
burden increases, since nearly all female worms are then mated, and we therefore regard the model
without mating as an approximation to the underlying mechanism. To alleviate the computational
burden while keeping the likelihood comparable across fits, we replaced $S(x)$ with independent
random effects for groups of locations $g$, defined below, setting $\log \mu_g = \beta_0 +
\sigma_g Z_g$ with $Z_g \sim N(0,1)$ integrated out numerically. This accounts for variation in burden
between groups but ignores spatial correlation, which we expect to have little effect on the comparison, and the estimation of $\omega$, since the two models differ only in how the diagnostics relate at a given mean burden. Each group $g$ is a location at which both diagnostics were surveyed, of which there are 15, and, as a check, we also formed larger groups by pooling locations within 5 and 10 km of each other.

\begin{table}[t]
\centering
\caption{Exploratory comparison of the LF observation model with and without mating.
We denote $\hat\omega$ as the value of $\omega$ that maximises the profile log-likelihood. The last two columns are differences in
maximised log-likelihood, namely the gain from dropping mating and the loss, without mating,
from setting $\omega \to \infty$.}
\label{tab:lf_mating_profile}
\footnotesize
\setlength{\tabcolsep}{3pt}
\begin{tabular}{rrcccc}
\hline
Pooling & & \multicolumn{2}{c}{$\hat\omega$} & Gain without & Loss at \\
\cline{3-4}
(km) & Groups & Mating & No mating & mating & $\omega \to \infty$ \\
\hline
0  & 15 & 0.20 & 0.75     & 7.0  & 0.5 \\
5  & 33 & 0.10 & $\infty$ & 41.5 & 0.0 \\
10 & 35 & 0.05 & $\infty$ & 27.6 & 0.0 \\
\hline
\end{tabular}
\end{table}

Table~\ref{tab:lf_mating_profile} summarises the results, obtained by fixing $\gamma = 0.97$
and $p_f = 0.5$ and based on the small number of locations sampled with both diagnostics.
With mating, adequate fits required very strong aggregation, with $\hat\omega$ between 0.05 and
0.2 and $\hat\alpha$ at or near its upper bound, and the model without mating fitted better in
all three analyses. Under polygamous mating, MF prevalence declines approximately with the
square of antigen prevalence at low transmission, whereas these data show a relationship closer
to proportionality. Without mating, the profile log-likelihood is relatively flat for
$\omega \geq 0.2$, and its value in the Poisson limit lies within 0.5 of the maximum in every
analysis. We therefore fit the full model without mating ($\tilde W_{ij} = W_{ij}$, dotted
arrow in Figure~\ref{fig:dag}) and with a Poisson worm burden, $\omega \to \infty$, under which
\begin{align}
\label{eq:lf_mf_nomating}
p^{\text{c}}_{ij} &= 1 - \exp\left\{-\mu_{ij}\left(1 - e^{-\alpha_i}\right)\right\}, \\
\label{eq:lf_ict_nomating}
p^{\text{b}}_{ij} &= \gamma\left[1 - \exp\left\{-\mu_{ij}/p_f\right\}\right].
\end{align}

\begin{table}[t]
\centering
\caption{Parameter estimates (with 95\% confidence intervals) for the doubly stochastic
geostatistical model (DSGM) without mating fitted to the lymphatic filariasis survey data. The
intercept $\beta_0$ refers to the log mean female worm burden and $\alpha$ to the detection
rate per female worm in a 20 microlitre thick blood smear. The spatial correlation scale $\phi$
is reported in kilometres.}
\label{tab:DSGM_lf_results}
\begin{tabular}{lcc}
\hline
Parameter & Estimate & 95$\%$ CI \\
\hline
$\beta_0$ & $-1.528$ & [$-1.561$, $-1.496$] \\[4pt]
$\sigma^2$ & $8.822$ & [$6.262$, $12.429$] \\
$\phi$ & $89.560$ & [$63.781$, $125.800$] \\[4pt]
$\alpha$ & $0.650$ & [$0.616$, $0.687$] \\
\hline
\end{tabular}
\end{table}

Table~\ref{tab:DSGM_lf_results} reports the parameter estimates. The estimate
$\hat\alpha = 0.650$ implies that a single female worm yields a detectable microfilarial signal
in a 20 microlitre smear with probability $1-e^{-\hat\alpha} = 0.478$, rising to 0.961 at 100
microlitres and to almost 1 at 1000 microlitres.
The model shows strong residual spatial variation with a practical range, that is, the distance
at which the spatial correlation function reaches 0.05, of about 270 km.

\begin{figure*}[t]
    \centering
    \includegraphics[width=\linewidth]{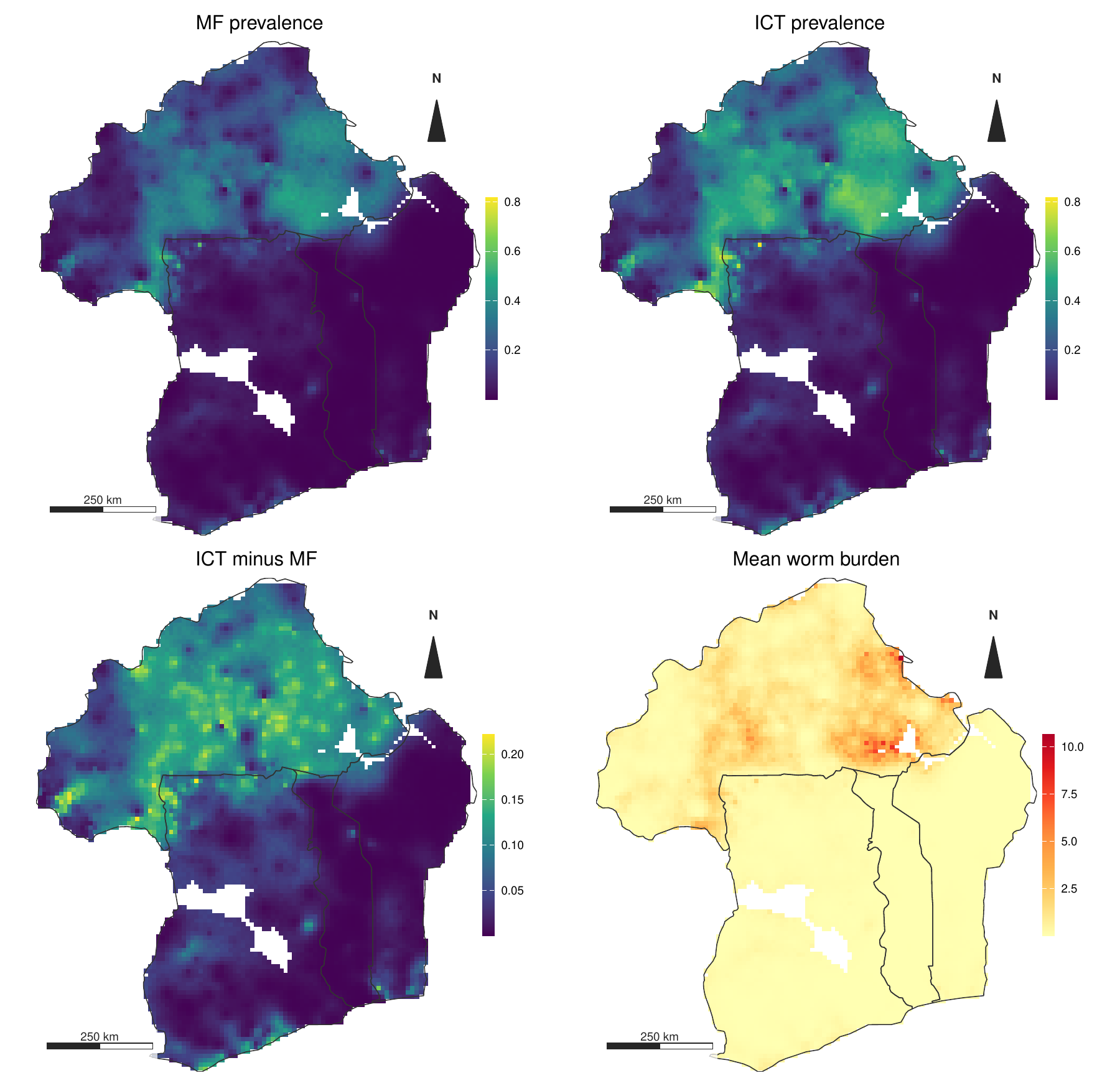}
    \caption{Predictive surfaces from the fitted joint diagnostic model for lymphatic filariasis in
Benin, Burkina Faso, Ghana and Togo. Top row: predicted microfilariae (MF) prevalence for a 20
microlitre thick blood smear, that is at $v_{i} = 1$ (left), and predicted immunochromatographic
test (ICT) prevalence (right), shown on a common colour scale. Bottom row: difference between
the ICT and MF prevalence surfaces (left) and predicted mean number of adult female worms per
person (right).}
    \label{fig:lf_pred_surfaces}
\end{figure*}

Figure~\ref{fig:lf_pred_surfaces} shows the predictive surfaces obtained from the
fitted model. The two prevalence maps in the top row display the same broad spatial pattern, with elevated prevalence concentrated
in the north east of the study region and lower prevalence across the south. The
difference surface in the bottom left panel is positive everywhere, as expected, indicating that
predicted ICT prevalence exceeds predicted MF prevalence at every location. The
magnitude of the difference is itself informative, since it is largest at
intermediate values of $\mu_{ij}$ and contracts where prevalence approaches
either extreme, so that the two diagnostics diverge most in areas of moderate
transmission and converge where infection is either rare or close to saturation.
The predicted mean female worm burden in the bottom right panel isolates a focal area of
heavy infection intensity in the north east that is less apparent on either
prevalence surface, since both prevalences saturate at high burden and therefore
compress differences in transmission intensity that the worm burden scale
preserves. These results illustrate how the DSGM provides wider insight into
the spatial variation of LF risk than existing multivariate geostatistical
approaches for multiple diagnostics by enabling inference on predictive targets that are derived from the spatial processes of worm burden and intensity of
infection.

We then compare the DSGM with the bivariate geostatistical model of \citet{amoah2020}, which we refer
to as Empirical MBG, since it combines the two diagnostics without a mechanistic link between
them. We treat MF as the gold standard within this framework because the microfilarial surveys are
only 292 against 989 for ICT, so that the abundant antigen data inform the sparser MF outcome, which can be used as an indicator of onward transmission. The model can then be expressed as
\begin{align}
\label{eq:amoah_ict}
\text{logit}\, p^{\text{b}}(x) &= \beta_1 + S_1(x), \\
\label{eq:amoah_mf}
\text{logit}\, p^{\text{c}}(x) &= \beta_2 + \zeta\, \text{logit}\, p^{\text{b}}(x) + S_2(x),
\end{align}
where $S_1(x)$ and $S_2(x)$ are independent zero mean stationary Gaussian processes with
exponential correlation functions, variances $\sigma_1^2$ and $\sigma_2^2$ and scale parameters
$\phi_1$ and $\phi_2$, and $\zeta$ quantifies the association between the two diagnostics. In
contrast with the DSGM, the relationship between MF and ICT prevalence is therefore linear on the
logit scale and modified by a second spatial process, at the cost of three additional parameters.

This framework cannot easily accommodate the heterogeneity
in the sampling volume. In the DSGM, the volume enters through $\alpha_i = \alpha/v_i$ inside
the detection mechanism of equation~\eqref{eq:lf_mf_nomating}, and the latent burden
$\mu_{ij}$ on which it acts is shared with the ICT component, so the antigen data identify
$\mu_{ij}$ and the effect of volume is separately identified. The Empirical MBG has no shared
latent burden, so volume can enter only as a covariate in equation~\eqref{eq:amoah_mf}. A term
in $\log b_i$ with a free coefficient is almost entirely confounded with $S_2(x)$, since
only 5 of the 280 MF locations were surveyed at more than one volume. Fixing the coefficient at
one removes that confounding but is misspecified, because it lets MF prevalence approach one as
more blood is examined, whereas examining more blood can at most reveal everyone who is already
infected, a ceiling that the mechanism in the DSGM sets at $1 - e^{-\mu_{ij}}$. For these reasons, we fit the Empirical MBG without a volume term.

Table~\ref{tab:amoah_lf_results} reports the maximum likelihood estimates for the Empirical MBG. The likelihood ratio statistic for
$\zeta = 0$ was 22.35 on one degree of freedom ($p < 0.001$), confirming that ICT data are
informative about MF prevalence. The estimate $\hat\zeta = 0.53$ implies that MF prevalence
increases less than proportionally with ICT prevalence on the logit scale. The process $S_1(x)$
shows large variance and a scale of about 70 km, comparable to the estimates of $\sigma^2$ and
$\phi$ for the DSGM in Table~\ref{tab:DSGM_lf_results}, whilst $S_2(x)$ has a smaller variance
and a shorter scale of about 15 km, capturing local departures of MF prevalence from the
relationship with ICT prevalence.

\begin{table}[t]
\centering
\caption{Parameter estimates (with 95\% confidence intervals) for the Empirical MBG model of \citet{amoah2020} fitted to the lymphatic filariasis survey data, with MF as the gold standard. The spatial scale parameters $\phi_1$ and $\phi_2$ are reported in kilometres.}
\label{tab:amoah_lf_results}
\begin{tabular}{lcc}
\hline
Parameter & Estimate & 95$\%$ CI \\
\hline
$\beta_1$ & $-3.399$ & [$-4.268$, $-2.530$] \\
$\beta_2$ & $-1.570$ & [$-2.118$, $-1.022$] \\[4pt]
$\zeta$ & $0.529$ & [$0.335$, $0.723$] \\[4pt]
$\sigma_1^2$ & $6.228$ & [$4.654$, $8.334$] \\
$\phi_1$ & $70.424$ & [$51.544$, $96.219$] \\[4pt]
$\sigma_2^2$ & $1.584$ & [$0.984$, $2.550$] \\
$\phi_2$ & $15.151$ & [$7.798$, $29.438$] \\
\hline
\end{tabular}
\end{table}

Predictive performance is assessed in two ways. Calibration is assessed with the AnPIT curves of
Section~\ref{sec:calibration}, adapted to the binomial structure of the LF data, whilst the
continuous ranked probability score (CRPS) and the scaled CRPS (SCRPS) \citep{bolin2023}
summarise calibration and sharpness jointly, with lower values of the CRPS and higher values of
the SCRPS indicating better predictions. Since neither outcome has a positive count component,
the assessment is carried out directly on the binomial predictive distribution and, unlike the
hookworm application, does not require a separate assessment of the zero and positive count
components. Each test set $\mathcal{D}_A$ consists of 243 randomly selected locations, about
20\% of the 1214 locations in the data, subject to a minimum pairwise separation of 50 km, and
this procedure is repeated over 10 independent splits, with the same test sets used for all
models.

\begin{table}[t]
\centering
\caption{Average continuous ranked probability score (CRPS) and scaled CRPS (SCRPS) over the 10 test sets for the lymphatic filariasis application. Lower values of the CRPS and higher values of the SCRPS indicate better predictions.}
\label{tab:lf_scores}
\begin{tabular}{lcc}
\hline
Model & CRPS & SCRPS \\
\hline
DSGM & 6.490 & $-1.744$ \\
Empirical MBG & 6.023 & $-1.688$ \\
\hline
\end{tabular}
\end{table}

\begin{figure*}[t]
    \centering
    \includegraphics[width=\linewidth, height=7cm, keepaspectratio]{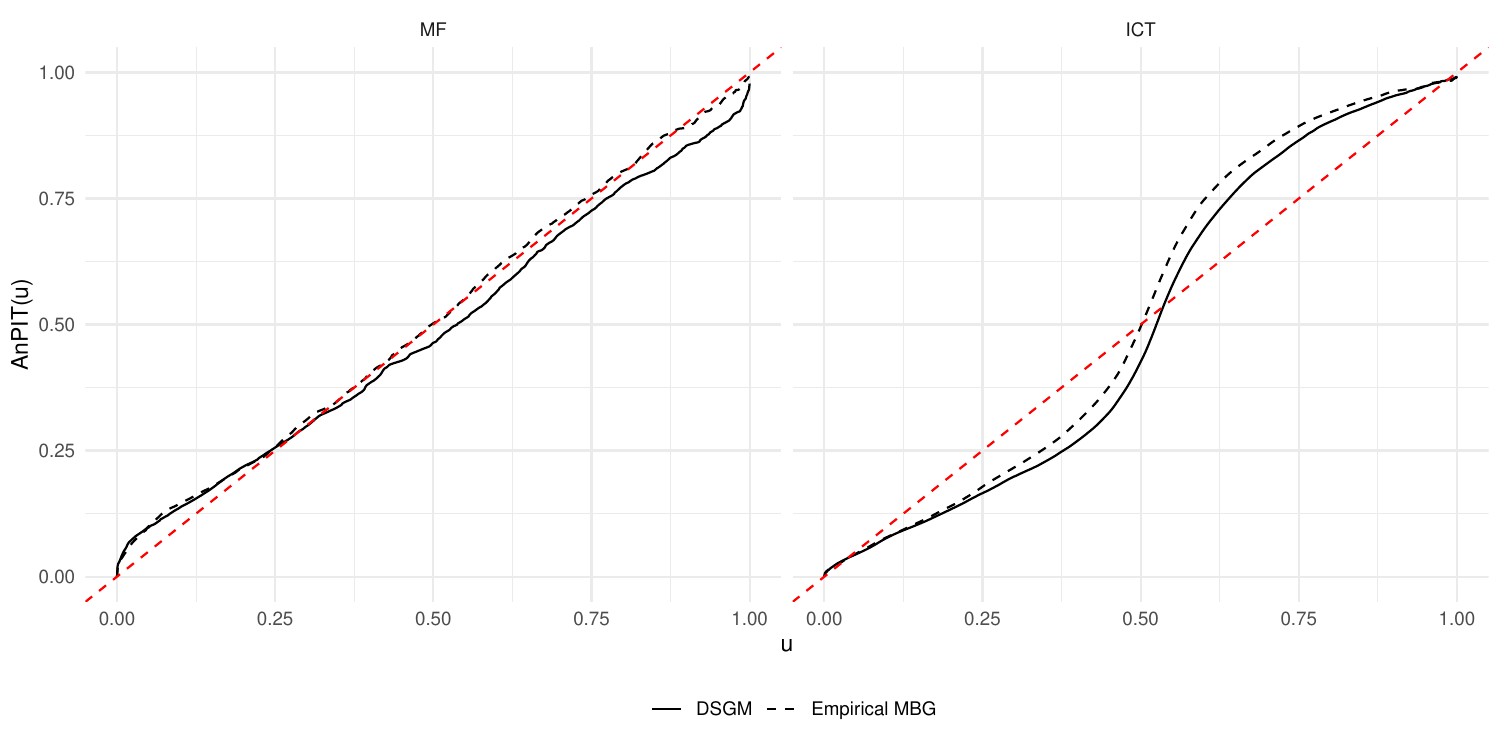}
    \caption{Calibration diagnostics for the lymphatic filariasis application: curves of the average non-randomized probability integral transform (AnPIT) for microfilariae (MF, left) and the immunochromatographic test (ICT, right), for the doubly stochastic geostatistical model (DSGM, solid) and the Empirical MBG model of \citet{amoah2020} (dashed). Each curve is the average of the AnPIT curves from the 10 test sets, and the red dashed line is the identity.}
    \label{fig:lf_anpit}
\end{figure*}

Figure~\ref{fig:lf_anpit} shows the AnPIT curves separately for each diagnostic. Both models are
well calibrated for MF, with only slight departures from the identity line. For ICT, both curves lie below the identity line for small
values of $u$ and above it for large values, so that the
predictive distributions are too wide and prediction intervals from the two models are conservative. This also suggests the lack of calibration in the DSGM does not arise from the mechanistic assumptions, and
a likely explanation is that a small number of ICT surveys report very high prevalence, which a
stationary Gaussian process without covariates can accommodate only by inflating its variance
everywhere. Both curves nonetheless cross the identity line close to $u = 0.5$, so the predictive
medians remain approximately unbiased. As noted in Section~\ref{sec:intro}, the decision to stop MDA rests on antigen
prevalence, so the calibration of the ICT predictions matters directly. The direction of the
departure is nonetheless the safer one, since intervals that are too wide delay stopping whilst
intervals that are too narrow risk stopping where transmission still persists.

Table~\ref{tab:lf_scores} shows that the Empirical MBG
attains both the lower CRPS and the higher SCRPS. The margin is small, however, and some advantage to the Empirical MBG is to be expected,
since the DSGM imposes considerably more structure on the relationship between the two
diagnostics whilst the Empirical MBG is free to absorb departures from it through a second
spatial process. This, together with the direct epidemiological interpretation of its parameters, provides a
compelling reason for preferring the DSGM.

\section{Links and lessons from N-mixture models}
\label{sec:nmixture}

N-mixture models were developed in ecology to estimate the number of animals at a set of
sites from counts that miss some of the animals present \citep{royle2004}. The number of
animals at each site is unobserved and varies between sites, and each site is visited several
times. The model assumes closure, that is, the number of animals at a site does not change
between visits, so that all counts at a site refer to the same unobserved quantity.
Table~\ref{tab:nmix} sets out the correspondence with the DSGM.

\begin{table*}[t]
\centering
\small
\caption{Correspondence between N-mixture models and the doubly stochastic geostatistical model (DSGM).}
\label{tab:nmix}
\begin{tabular}{>{\raggedright\arraybackslash}p{4.2cm}>{\raggedright\arraybackslash}p{4.6cm}>{\raggedright\arraybackslash}p{5.6cm}}
\toprule
 & \textbf{N-mixture model} & \textbf{DSGM} \\
\midrule
Unobserved quantity & Number of animals at a site & Number of worms in a host \\
What is recorded & Number of animals seen & Number of eggs in a stool sample \\
How the record arises & Each animal is seen or missed & Each mated female sheds a variable number of eggs \\
Repeated observation & Visits on different days & Stools on different days \\
Closure & Short survey season & Adult worms live for years \\
Auxiliary data & Marked animals & Antigen tests, worm counts \\
\bottomrule
\end{tabular}
\end{table*}

Most rows of Table~\ref{tab:nmix} are direct analogues. The host plays the role of the site
and the worm burden that of the number of animals, so that the DSGM can be viewed as a
spatially structured N-mixture model. Stools collected on different days are the counterpart
of repeated visits, and closure is plausible over a few days given the long life span of
adult worms. Antigen tests and worm counts play the role of marked animals, since they inform
the burden independently of the egg count.

The two frameworks diverge in how the observation arises. In an N-mixture model each animal is
either seen or missed, so that the count is a thinning of the number present and never
exceeds it. In the DSGM each mated female instead sheds a variable number of eggs, with mean
$\alpha_i$, so that the count usually far exceeds the number of worms. Mating has no
counterpart in N-mixture models, since it makes the contribution of each worm depend on the
burden itself. When only the presence of eggs or MF is recorded, as in the application of
Section~\ref{sec:lf_ghana_app}, and $\nu \to \infty$, each mated female is either detected or
missed, with probability $1 - e^{-\alpha_i}$ of being detected, and a host tests positive if
at least one is detected. Given the number of mated females, the probability that a host
tests positive then has the same form as in the model of \citet{royle2003}, in which a
species is detected at a site if at least one of the animals present is detected, although
only mated females, and not all worms, can be detected. The correspondence does not hold,
however, when the number of eggs or MF is recorded, since $\alpha_i$ is then the mean number
of eggs or MF that a mated female contributes to the sample, rather than a probability, and
each worm may contribute many times to the count. The case of a finite value for $\nu$
implies that variation in output between days affects all worms in a host at once, so that on
a day of low output they are all more likely to be missed together. This is the analogue of
the beta binomial N-mixture model, which \citet{martin2011} introduced to account for the
correlated behaviour of individuals, and in which the detection probability varies randomly
between sites and visits and is shared by all animals present at a site. They also found that ignoring such correlation leads to an overestimate
of abundance. \citet{knape2018} showed that this holds generally, with unmodelled
overdispersion in detection inflating estimated abundance and unmodelled overdispersion in
abundance deflating it. Although these results are established for repeated visits, the same
issue arises when a single sample is taken per individual, because $\nu$ is then identified through the assumed form of the count distribution rather than through replication. Not accounting for variation in output between days, which corresponds to the limiting case
$\nu \to \infty$, can therefore lead to an underestimate of $\alpha$ and an overestimate of the
worm burden, and this is what we find in the hookworm application, where fitting a model with $\nu \rightarrow \infty$ (not shown here) lowers $\hat\alpha$ substantially.

The main lesson from N-mixture models concerns identifiability. With a single visit, the count
is informative only about the product of abundance and detection. With repeated visits, the
ability to separate the two depends entirely on the covariance between counts made at the
same site on different visits, which arises because these counts share the same number of
animals \citep{barker2018}. In the DSGM, the covariance between stools from the same individual
depends only on the worm burden, so that repeated stools separate $\alpha$ from the mean
burden and its aggregation $\omega_0$. The differences between stools from the same individual,
which cannot be due to the burden since it is the same on both days, then identify the
variation in output between days governed by $\nu$. In this sense, $\alpha$ plays the role of
the detection probability as the factor linking the latent count to the mean observed count,
although for egg counts it is a mean number of eggs per worm rather than a probability. In the
application of Section~\ref{sec:sth_kenya_app}, one stool was collected per individual, which
corresponds to a single visit. A high proportion of zero counts with a few large ones may then
reflect either few worms with a high egg output or large variation in output between days,
and the model can separate the two only through the assumed shape of the count distribution.
A second stool from the same individual would resolve this directly, since differences between
individuals that persist across days reflect the worm burden, whereas those that do not reflect
variation in output. Ignoring mating for simplicity, repeated stools inform the variance of
the worm burden, $\mu_{ij} + \mu_{ij}^2/\omega_{ij}$, with $\omega_{ij} = \omega_0 \mu_{ij}^{\xi}$, which is the sum of a term due to worms
being discrete and a term due to aggregation. When $\xi = 1$ the second term reduces to
$\mu_{ij}/\omega_0$, so that both terms are proportional to the mean, and only their combined
effect, and hence not $\alpha$ and $\omega_0$ separately, can be estimated reliably.

Furthermore, even with repeated stools, the separation of $\alpha$ from the burden relies on
the assumed distributions of worms and eggs. To see why, let $R_{ij} = \alpha_i \tilde W_{ij}$
denote the expected count for an individual $j$ on a typical day. Given $R_{ij}$, stools $k = 1, 2$
from different days are independent with variance $R_{ij} + R_{ij}^2/\nu$, so that
\begin{align*}
\mathrm{E}(Y_{ijk}) &= \mathrm{E}(R_{ij}), \\
\mathrm{Cov}(Y_{ij1}, Y_{ij2}) &= \mathrm{Var}(R_{ij}), \\
\mathrm{Var}(Y_{ijk}) &= \mathrm{E}(R_{ij}) + \mathrm{Var}(R_{ij})\\
  &\quad + \{\mathrm{Var}(R_{ij}) + \mathrm{E}(R_{ij})^2\}/\nu.
\end{align*}
The means, variances and covariances of repeated stools therefore depend on how $R_{ij}$
arises only through its mean and variance, and any other model for $R_{ij}$ with the same mean
and variance fits them equally well. This is the argument of \citet{barker2018}, who showed
that an N-mixture model and a model that does not include the number of animals, matched in
their first two moments, could not be told apart by the data. To illustrate this, consider a spatial extension of the egg count component of the model of
\citet{prada2018} for \textit{Schistosoma mansoni}, in which
$R_{ij} = Z_{ij}\Lambda_{ij}$. Here $Z_{ij}$ is a latent indicator, equal to one with probability $\pi_{ij}$ and to zero for children who are uninfected or have undetectable infection, and $\Lambda_{ij}$ is a continuous Gamma distributed intensity among the infected, with no representation of worms. Since the mean and variance of $\alpha_i \tilde W_{ij}$ depend on the location only through $\mu_{ij}$, the parameters $\pi_{ij}$ and the mean and variance of $\Lambda_{ij}$ can be defined as functions of $\mu_{ij}$, driven by the same covariates and spatial process, that match these two moments at every location. The two models then differ only in the proportion of zero counts and
the shape of the distribution of small positive counts, which under the DSGM is a mixture over
the number of mated females and under the latent class model is a single continuous mixture.
Targets defined on the observed scale, such as prevalence and mean intensity, are therefore
likely to be robust to the choice between the two, whereas $\alpha$, the mean worm burden, the
prevalence of infection and the sensitivity of the diagnostic depend on this choice. In capture
recapture studies, marked animals resolve this problem because recaptures inform detection
without reference to abundance, and \citet{barker2018} recommend collecting such auxiliary
data whenever absolute abundance is of interest. The analogue for the DSGM is a measure of the
worm burden that does not depend on egg output, such as actual worm counts or antigen tests of
known sensitivity. Combined with repeated stools, such data would provide the most informative
basis for comparing the DSGM with alternatives.

Several implications for survey design follow from the literature on N-mixture models, and these mostly reaffirm general principles of study design. The first is that replication within units is needed to separate variation within units from variation between them. \citet{dennis2015} showed that, with few visits per site and low detection, N-mixture models readily yield infinite estimates of abundance. For this reason, they recommended more than two visits per site, suggesting that additional visits at a subset of sites are worth exploring. For the DSGM, this points to collecting at least three stools on different days from a subsample of individuals. The second is that the data should span the range of conditions over which the model is to be estimated. \citet{royle2003} noted that, with presence and absence data, high abundance leaves little ability to characterise the distribution of abundance, since animals are then detected almost every time. Likewise, for binary diagnostics such as those in the LF application, locations where prevalence approaches saturation carry little information on the burden, and estimating $\xi$, which governs how aggregation changes with the mean burden, requires locations covering a wide range of intensities, including low ones. Finally, two points follow from the structure of the DSGM itself. Additional smears from the same stool cannot replace stools collected on different days, since they share the same daily output, and repeated surveys of the same locations at varying times after treatment are needed to inform $\delta$ and $\kappa$, the parameters that govern the impact of MDA on worm burden.

\section{Using geostatistical models as the front-end of transmission models}
\label{sec:frontend}
An alternative approach, developed over the last few years, starts from the opposite end of our proposal. Rather than bringing the principles of transmission models into a geostatistical model, the output of a geostatistical model is integrated into a transmission model, a link identified as a research priority by \citet{basanez2012}. In this framework, the geostatistical model provides predictive samples of prevalence at each location. Parameters of the transmission model are then drawn from a prior distribution, and each draw is weighted according to how well the prevalence it implies agrees with the predictive distribution of the map, so that the weighted samples form a location specific prior for the state of transmission \citep{touloupou2022, retkute2021}. The transmission model is then projected forward from these samples under alternative control strategies.
 
This approach has been used to produce subnational projections towards the 2030 targets for neglected tropical diseases. \citet{touloupou2024} weighted simulations from three LF transmission models against a prevalence map at 5 km resolution to project the impact of MDA across 44 countries in sub-Saharan Africa. \citet{prada2024} combined historical prevalence maps with the same models and with intervention histories in Ethiopia. \citet{retkute2021} illustrated the approach on several diseases, including ascariasis in Ethiopia, where the mean worm burden and the aggregation parameter of the transmission model were weighted against a geostatistical prevalence map.
 
 Which of the two approaches should be preferred depends on the research question. When the aim is to project infection forward in time, or to compare future control strategies, transmission models informed by geostatistical predictions provide the better solution, since these questions require the full dynamics of transmission, which our framework does not attempt to capture. When the aim is instead to understand the burden of infection over the period covered by the surveys, for example by mapping prevalence and intensity, assessing the impact of past rounds of MDA or relating the results of different diagnostics, the framework proposed here offers a principled basis for inference driven mostly by the data. In this setting it may also be preferred to empirical geostatistical models that are agnostic to the biology of infection, whenever biological interpretability or a richer set of predictive targets is required.

Since the DSGM already describes infection in terms of the worm burden, it may seem natural to use its estimates as the input to a transmission model. We do not recommend this use and instead advise the use of disease agnostic geostatistical models whenever their inferences are to serve as the input to a transmission model. The DSGM is designed as a standalone framework, and its latent quantities are defined under its own assumptions on aggregation, mating and the effect of MDA. Passing them on to a transmission model risks combining contradictory assumptions, for example where the transmission model includes density dependent fecundity or a different mating function. Agnostic models that target quantities on the observable scale, such as prevalence or egg counts for a given diagnostic, avoid this problem, since each biological assumption is then made in one model only.

\section{Discussion}
\label{sec:discussion}

We have proposed a unified framework for the analysis of helminth infection data within model-based geostatistics, in which a latent worm burden process links spatial variation in transmission to the outcomes of different diagnostics. The framework builds on the approaches used in disease transmission modelling and borrows from them some of the components that describe how worms are distributed among hosts, mate and produce eggs or microfilariae, and how these are impacted by MDA. The resulting models retain much of the flexibility of geostatistical models that are not grounded in the biology of the disease, while allowing the definition of additional predictive targets of epidemiological relevance. 

It is important to highlight that the framework applies to helminths whose adult worms do not multiply within the host, so that
the burden of an individual grows only through exposure to infective stages and can be linked
to the environment through the spatial process. This covers the soil-transmitted helminths,
the schistosomes and the filarial worms summarised in Table~\ref{tab:ntds}, which mainly differ in the mating rule, the sex ratio and the diagnostics used. \textit{Strongyloides stercoralis} is an important exception to consider, given its public health relevance in low-middle income countries \citep{buonfrate2020}. Its parasitic females reproduce without males, and its autoinfective cycle allows
the burden of a host to increase without new exposure, so that the burden reflects both the
environment and the history of infection within the host. A suitable formulation in this case would represent the burden as the outcome of exposure followed by within-host multiplication, for
example through a branching process whose offspring distribution determines the risk of
hyperinfection. The observation layer would also need to allow for the highly intermittent
excretion of larvae, which makes the probability of a negative sample from an infected host
much larger than for egg-producing species.

When considering the wider applicability of the DSGM, for example to animal hosts, similar
issues to those considered above arise. Veterinary parasitology offers data that are rarely
available for humans, since worm burdens can be counted directly at necropsy
\citep{wood1995, grenfell1995}, and these could help to estimate the link between burden and
egg output rather than assuming it. However, even for the same or closely related helminths,
the processes that govern the worm burden can differ between human and animal hosts. For example, in pigs infected with \textit{Ascaris suum}, a close relative of the human roundworm, more than 95\% of the larvae that reach the small intestine are eliminated within three weeks of infection in a so called self cure reaction \citep{masure2013}. The DSGM implicitly assumes that the proportion of acquired worms that reach adulthood is constant. If a reaction of this kind varies between herds, the model can still be fitted, but the spatial variation it captures would reflect host response as well as exposure. Also, if it varies between animals, the aggregation parameter would partly describe differences in host response rather than in exposure. The DSGM could therefore be applied to data from animals, but the interpretation of its parameters, and the plausibility of its assumptions, would need to be reconsidered for each host and parasite.

Finally, the DSGM can be seen as the analogue for helminths of the N-mixture models used to
estimate animal abundance (Section~\ref{sec:nmixture}), with the host in the role of the site
and the worm burden in that of the number of animals. This correspondence is particularly useful in explaining the main
limitations of our applications. With a single stool per individual, the counts inform only the
product of the output per mated female and the mean burden; their separation, like that of
detection and abundance in N-mixture models, relies on the assumed distributions of worms and
eggs. The same correspondence, however, also provides a basis for improving data collection. As
outlined in Section~\ref{sec:nmixture}, repeated stools from a subsample of individuals,
surveys spanning a range of intensities, direct measures of burden or antigen tests on some
hosts, and repeated surveys at varying times after treatment would each strengthen the
identification of the model, and the merits of such designs could be assessed via simulation studies. We believe that developing survey designs for the joint estimation of prevalence and
intensity of infection along these lines is an important direction for future research.

\begin{appendix}

\section{Monogamous mating}
\label{app:mono}

Schistosomes pair monogamously, so that the number of egg-laying females is the number of
pairs, $\tilde W_{ij} = \min(W_{ij}, M_{ij})$ \citep{may1977}. Since, conditionally on $W_{ij} = w$, $\Lambda_{ij}$ has a Gamma distribution with shape
$\omega + w$, $M_{ij}$ is then negative binomial with shape $\omega + w$ and mean
$(\omega + w)\,q\mu_{ij}/(\omega + \mu_{ij})$, where $q = (1 - p_f)/p_f$, and symmetrically
for $W_{ij}$ given $M_{ij} = w$. Hence, for $w \geq 1$,
\begin{equation}
\label{eq:mated_mono}
\begin{split}
P(\tilde W_{ij} = w) ={}& \mathrm{NB}(w;\, \mu_{ij}, \omega)\\
&\times P(M_{ij} \geq w \mid W_{ij} = w)\\
&+ \mathrm{NB}(w;\, q\mu_{ij}, \omega)\\
&\times P(W_{ij} \geq w + 1 \mid M_{ij} = w),
\end{split}
\end{equation}
where the two terms correspond to females and males, respectively, being the scarcer sex,
and the conditional probabilities are negative binomial survival functions. The cost of
evaluating \eqref{eq:mated_mono} is therefore linear in $w$, as under polygamous mating. Since $\min(W_{ij}, M_{ij}) \geq 1$ if and only if $W_{ij} \geq 1$ and $M_{ij} \geq 1$, the probability of at least one mated female is the same as under polygamous mating \citep{maywoolhouse1993}.

The remaining expressions of Section~\ref{sec:model} change only through the distribution
of $\tilde W_{ij}$. The likelihood and the prevalence \eqref{eq:prob_gr_zero} keep their
form with \eqref{eq:mated_mono} in place of \eqref{eq:mated}, and the moments of
$\tilde W_{ij}$, which no longer have a closed form, are obtained by summation, as is the
prevalence in the limit $\nu \to \infty$, $1 - \sum_{w} P(\tilde W_{ij} = w)\,e^{-\alpha_i w}$.
For $p_f = 0.5$ and large burdens, a normal approximation to $W_{ij} - M_{ij}$ gives
$\mathrm{E}(\tilde W_{ij} \mid \Lambda_{ij}) \approx \Lambda_{ij} - 0.56\,\Lambda_{ij}^{1/2}$,
so that the proportion of mated females approaches one more slowly than under polygamous
mating. For $p_f \neq 0.5$, $\mathrm{E}(\tilde W_{ij})/\mu_{ij}$ tends to
$\min\{1, (1 - p_f)/p_f\}$, so that the sex ratio affects mean intensity at all burdens.
The parameter $\alpha$ is then the mean egg output per worm pair.

\section{Moment-matched approximation of the distribution for positive counts}
\label{app:snb}

A faster alternative to the exact likelihood of Section~\ref{sec:inference} replaces
$f(\cdot \mid Y_{ij} > 0, S(x_i))$ by a shifted negative binomial distribution. If $Z$ is
negative binomial, then $Y = 1 + Z$ has support $\{1, 2, \ldots\}$, matching that of the
positive raw counts. Formulating the likelihood on raw rather than standardised counts is
what makes this unit shift appropriate, since the smallest positive raw count is one,
whereas the smallest positive standardised count is $v_i$. The parameters of $Z$ are
obtained by matching its mean and variance to $\mu_{C,ij} - 1$ and $\sigma^2_{C,ij}$, where
\begin{align}
\mu_{C,ij} &= \mathrm{E}\left\{Y_{ij} \mid Y_{ij} > 0, S(x_i)\right\}
             = \frac{\alpha_i\, \tilde\mu_{ij}}{p_{ij}}, \\
\sigma^2_{C,ij} &= \mathrm{Var}\left\{Y_{ij} \mid Y_{ij} > 0, S(x_i)\right\} \nonumber\\
             &= \frac{\mathrm{Var}\{Y_{ij} \mid S(x_i)\} + \alpha_i^2\tilde\mu_{ij}^2}{p_{ij}} - \mu_{C,ij}^2,
\end{align}
with the moments of $Y_{ij}$ given in Section~\ref{sec:model}. \citet{truscott2019} use a
similar moment-matched negative binomial, although for the total egg count of each study
cluster rather than for individual counts.

This approximation avoids the sums over the number of mated females for the positive
counts and can therefore be used to obtain initial values quickly. It should not, however,
be used for final inference. The exact distribution of a positive count is a mixture over the
number of mated females, and a two parameter distribution matched only in its first two
moments cannot reproduce its shape at small counts, which, as discussed in
Section~\ref{sec:nmixture}, carries much of the information on $\alpha$ and $\nu$. In simulations from the model (not presented here), fits based on this approximation gave biased estimates of $\alpha$, $\omega_0$, $\xi$ and $\nu$, even though prevalence and mean intensity were well reproduced. 

\end{appendix}

\begin{acks}[Acknowledgments]
We would like to thank Evidence Action’s Deworm the World Initiative and the Kenya Medical Research Institute (KEMRI) for obtaining and providing the Kenya data set. 

The computations described in this paper were performed using the University of Birmingham’s BlueBEAR HPC service, which provides a High Performance Computing service to the University’s research community. See \url{https://www.birmingham.ac.uk/bear} for more details.
\end{acks}

\begin{funding}
This work was carried out under the Geostatistics for Global Health project, funded by the Gates Foundation (grant no. INV-095716).
\end{funding}

\section*{Statement on AI use}
Claude (Anthropic) was used to aid in preparing the text, by proposing wording for some passages whose content and arguments were specified, and subsequently revised, by the authors. It was also used to assist with the development and debugging of R and C++ code for model fitting and analysis, and with literature searches and the checking of references. All content, analyses and conclusions are the authors' own, and the authors take full responsibility for the article.

\bibliographystyle{spr-ims-nameyear}
\bibliography{references}

\end{document}